\documentclass[twocolumn,trackchanges]{aastex701}

\usepackage{gensymb,bm}

\begin{document}

\title{Global JWST Observations of Europa's CO$_2$ Reveal Widespread Association with Chaos Terrain and a Trailing Hemisphere Depletion}

\author[orcid=0000-0002-4901-7693,sname='Goldberg']{Charles E. Goldberg}
\affiliation{Department of Astronomy \& Astrophysics, University of California, San Diego, La Jolla, CA 92093, USA}
\email[show]{cegoldberg@ucsd.edu}  

\author[orcid=0000-0002-0767-8901, sname='Trumbo']{Samantha K. Trumbo} 
\affiliation{Department of Astronomy \& Astrophysics, University of California, San Diego, La Jolla, CA 92093, USA}
\email[]{satrumbo@ucsd.edu}

\author[orcid=0000-0002-7451-4704,sname=Davis]{M. Ryleigh Davis}
\affiliation{Department of Astronomy \& Astrophysics, University of California, San Diego, La Jolla, CA 92093, USA}
\email[]{rdavis@caltech.edu}\affiliation{Division of Geological and Planetary Sciences. California Institute of Technology, Pasadena, CA 91125, USA}

\author[orcid=0000-0002-8255-0545, sname=Brown]{Michael E. Brown}
\affiliation{Division of Geological and Planetary Sciences. California Institute of Technology, Pasadena, CA 91125, USA}
\email[]{mbrown@caltech.edu}

\author[orcid=0000-0002-1551-3197, sname=Loeffler]{Mark J. Loeffler}
\affiliation{Department of Astronomy and Planetary Science, Northern Arizona University, Flagstaff, AZ 86011-6010, USA}
\email[]{Mark.Loeffler@nau.edu}

\begin{abstract}

For over two decades Europa has been known to host trapped CO$_2$ on its surface, yet the origin and physical state of this CO$_2$ have remained elusive. Recent JWST observations of Europa's leading hemisphere showed that its CO$_2$ is associated with the Tara Regio chaos region, potentially reflecting an internal carbon source, and that the $^{12}$CO$_2$ $\nu_3$ asymmetric stretch band exhibits a complex double-peaked structure. Here, we present the first full-surface observations of Europa's CO$_2$ from JWST NIRSpec. In support of an endogenic interpretation for Europa's CO$_2$, we find a spatial association between the strength of the $^{12}$CO$_2$ absorption and low-latitude disrupted chaos terrain across most of the surface. However, the trailing side displays weaker CO$_2$ bands and no chaos association, implying a different governing process for CO$_2$. We suggest that the preferential magnetospheric bombardment of the trailing hemisphere may result in CO$_2$ loss via physical or chemical processes. While the shape and location of the $^{12}$CO$_2$ $\nu_1+\nu_3$ band at 2.697 $\pm\  0.0002\ \micron$ and the $^{13}$CO$_2$ $\nu_3$ band at 4.383 $\pm\ 0.0004\ \micron$ are consistent across the surface, the $^{12}$CO$_2$ $\nu_3$ band displays a shoulder at 4.240 $\micron$ and two distinct minima near 4.25 $\micron$ and 4.27 $\micron$, which vary in relative strengths and positions. Though comparison with laboratory CO$_2$ mixtures reveals no conclusive match to Europa's CO$_2$ spectrum, these global JWST observations provide constraints on the spatial and spectral behavior of Europa's CO$_2$ that will guide future experiments seeking to understand its origin and physical state.

\end{abstract}


\section{Introduction} \label{sec:intro}

CO$_2$ was first detected on Europa by the Galileo spacecraft over two decades ago \citep{McCord1998}, and remains the only confirmed carbon-bearing species on the satellite. Because CO$_2$ ice is unstable at Europa's surface conditions, it must be trapped by an unidentified host material (\cite{McCord1998}, \cite{Carlson2009}). Indeed, the asymmetric stretch ($\nu$$_3$) absorption of CO$_2$ observed by Galileo near 4.25 $\micron$ was detected at shorter wavelengths than expected for crystalline CO$_2$ ice \citep{McCord1998, Carlson2009}. However, though a tentative correspondence to dark material was suggested \citep{Hansen2008}, the quality of the Galileo spectra during close flybys of Europa was too limited by radiation-induced detector noise to provide robust constraints on the spatial distribution or physical state of the CO$_2$ \citep{Carlson2009}. As a result, it remained unknown whether Europa's CO$_2$ was exogenic (i.e. from meteorite or cometary impacts), endogenic (from the ice shell or ocean), or radiolytically produced from the irradiation of undetected precursor carbon-bearing material. Thus, the relationship between the CO$_2$ and the subsurface chemistry remained poorly constrained following the Galileo mission.

The arrival of the James Webb Space Telescope (JWST) presented the first opportunity since Galileo to characterize Europa's CO$_2$ and address these outstanding questions regarding its nature and origin. Initial JWST observations of Europa's leading hemisphere showed a strong association between the CO$_2\ \nu_3$ band and large-scale regions of disrupted chaos terrain \citep{Trumbo2023, Villanueva2023, Cartwright2025, Yoffe2026}. This association with geologically young regions suggested that Europa's CO$_2$ is endogenically sourced from beneath the surface, though the data do not preclude the possibility that the CO$_2$ was produced radiolytically from endogenic carbonates or organics emplaced from the interior \citep{Trumbo2023,Villanueva2023,Cartwright2025}.

These initial JWST observations of Europa's leading hemisphere also detected the symmetric + asymmetric stretch ($\nu$$_1$ + $\nu$$_3$) absorption of CO$_2$ near 2.7 $\micron$ for the first time and revealed Europa's CO$_2\ \nu_3$ band to have two discrete minima---one near 4.25 $\micron$ and a second near 4.27 $\micron$ \citep{Trumbo2023, Villanueva2023}. These discoveries provided additional spectral detail that could inform how the CO$_2$ is stabilized, but analyses of these data found that the Europa spectrum did not match CO$_2$ in amorphous solid water (ASW), CO$_2$ clathrate, or CO$_2$ in several phyllosilicate minerals \citep{Oancea2012,Hibbitts2007,Trumbo2023}. Though Europa's $\nu$$_3$ band can be modeled using a mixture of pure CO$_2$ ice and CO$_2$ in a methanol-dominant ice mixture \citep{Villanueva2023}, pure CO$_2$ ice is not stable \citep{Carlson2009, Fray2009} and methanol (which has strong IR features in the JWST wavelength range) has not been detected \citep{Villanueva2023}. Thus, no host materials that can both reproduce the spectral characteristics of Europa's CO$_2$ and present a plausible surface species have been identified, and the state and origin of Europa's CO$_2$ remain unclear.

Furthermore, the interpretation of Europa's CO$_2$ as endogenic is based solely on observations of the leading hemisphere, which could not determine if the association between CO$_2$ and chaos terrain continues across the rest of the surface. Understanding how the CO$_2$ varies more widely across Europa's geologic features, including whether it is present on the more highly irradiated and sulfur-bearing trailing hemisphere, could provide crucial information about both the origin and trapping mechanism of Europa's CO$_2$.

Here, we present global JWST observations of Europa's CO$_2$, which span all longitudes, including the highly irradiated trailing hemisphere. We map the distribution of Europa's CO$_2$ across the entire surface and investigate how its spectral characteristics vary in regards to geology, composition, and magnetospheric bombardment patterns. Our analysis constrains the origin and physical state of the CO$_2$ and reveals important clues that may inform future laboratory work that will investigate its trapping mechanisms.\\

\section{Methods} \label{sec:methods}

\subsection{Data Reduction}
We use all available visits from JWST programs 1250, 4023, and 9230. The observations were obtained with the NIRSpec IFU G235H and G395H high-resolution gratings, yielding a spectral range of 1.7-5.3 $\mu$m at a resolving power of R$\sim$2,700 at each grating's central wavelength. Details of the observations are shown in Table \ref{tab:data}. We note that program 9230 essentially replicated the G395H geometries of programs 1250 and 4023, with the exception of the sub-Jovian side, which differed substantially in sub-observer longitude. The program 1250 G235H and G395H grating observations used 2 groups per integration with 5 integrations for each exposure and a 2 point dither pattern (for a total of 10 integrations). Programs 4023 and 9230 acquired G395H data with 5 groups per integration and 5 integrations per exposure, for a total of 20 integrations across 4 dithers. The G235H data for proposal 4023 had nearly identical parameters, but with only 2 groups per integration. Total exposure times for each observation are reported in Table \ref{tab:data}. We then reduced the data using Version 1.18.1 of the JWST calibration pipeline and employing the ``ifualign" option and exponential modified-Shepard's method for weighting during cube building \citep{law20233d}.

\begin{deluxetable*}{cccccccc}
\startdata
        \\
        & \textbf{Observation} & \textbf{Observation} & \textbf{Exposure} &  & & \textbf{Central} &  \\
        \textbf{Program} &\textbf{Date (UTC)} & \textbf{Time (UTC)} & \textbf{Time (s)} & \textbf{Grating} & \textbf{Filter} & \textbf{Longitude ($^{\circ}$W)} & \textbf{Hemisphere}\\
        \hline
        1250 & 2022-11-23 & 08:01:46 & 644 & G235H & f170lp & 92 & leading \\
        4023 & 2024-01-10 & 05:27:04 & 644 & G235H & f170lp & 152 & anti-Jovian \\
        4023 & 2024-09-23 & 08:14:04 & 644 & G235H & f170lp & 252 & trailing \\
        4023 & 2024-09-27 & 16:25:08 & 644 & G235H & f170lp & 331 & sub-Jovian \\ \hline
        1250 & 2022-11-23 & 08:20:44 & 644 & G395H & f290lp & 93 & leading \\
        4023 & 2024-01-10 & 05:52:23 & 1288 & G395H & f290lp & 154 & anti-Jovian \\
        4023 & 2024-09-23 & 08:39:24 & 1288 & G395H & f290lp &  253 & trailing \\
        4023 & 2024-09-27 & 16:50:27 & 1288 & G395H & f290lp & 333 & sub-Jovian \\ \hline
        9230 & 2025-01-29 & 05:38:09 & 1288 & G395H & f290lp & 266 & trailing \\
        9230 & 2025-02-10 & 04:31:22 & 1288 & G395H & f290lp & 38 & leading/sub-Jovian \\
        9230 & 2025-02-10 & 17:29:07 & 1288 & G395H & f290lp & 93 & leading \\
        9230 & 2025-02-11 & 08:27:35 & 1288 & G395H & f290lp & 156 & anti-Jovian \\
    \enddata
    \caption{Europa observations with grating, filter, central longitude, and hemisphere at the time of each observation. The spaxel size for the observations ranged from 320-347 km spaxel$^{-1}$, with an average of 336 km spaxel$^{-1}$.}
    \label{tab:data}
\end{deluxetable*}

The final data products after calibration are spectral cubes with 0.1$\arcsec$ by 0.1$\arcsec$ spatial pixels or ``spaxels" (approximately 336 km $\times$ 336 km spaxel scale at the sub-observer point), which is consistent with the diffraction limit of JWST at 2.4 $\micron$. We then divided the Europa spectra by the spectrum of a solar type star to remove the solar signal and convert to reflectance. We achieved this by oversampling the spectrum of the solar analog star P330E (\cite{Colina1997} from JWST program 1538 \citep{Gordon2022}), applying sub-pixel wavelength shifts to match the solar lines in each Europa cube, and then dividing it from the Europa spectra. We then shifted the wavelengths of the solar-corrected Europa cubes to Europa's rest frame, although this only resulted in a wavelength shift of $\approx10^{-4}\ \micron$.

\subsection{CO$_2$ Band Measurements} \label{sec: fitting}
\begin{figure*}
    \centering
    \includegraphics[width=1.05\linewidth]{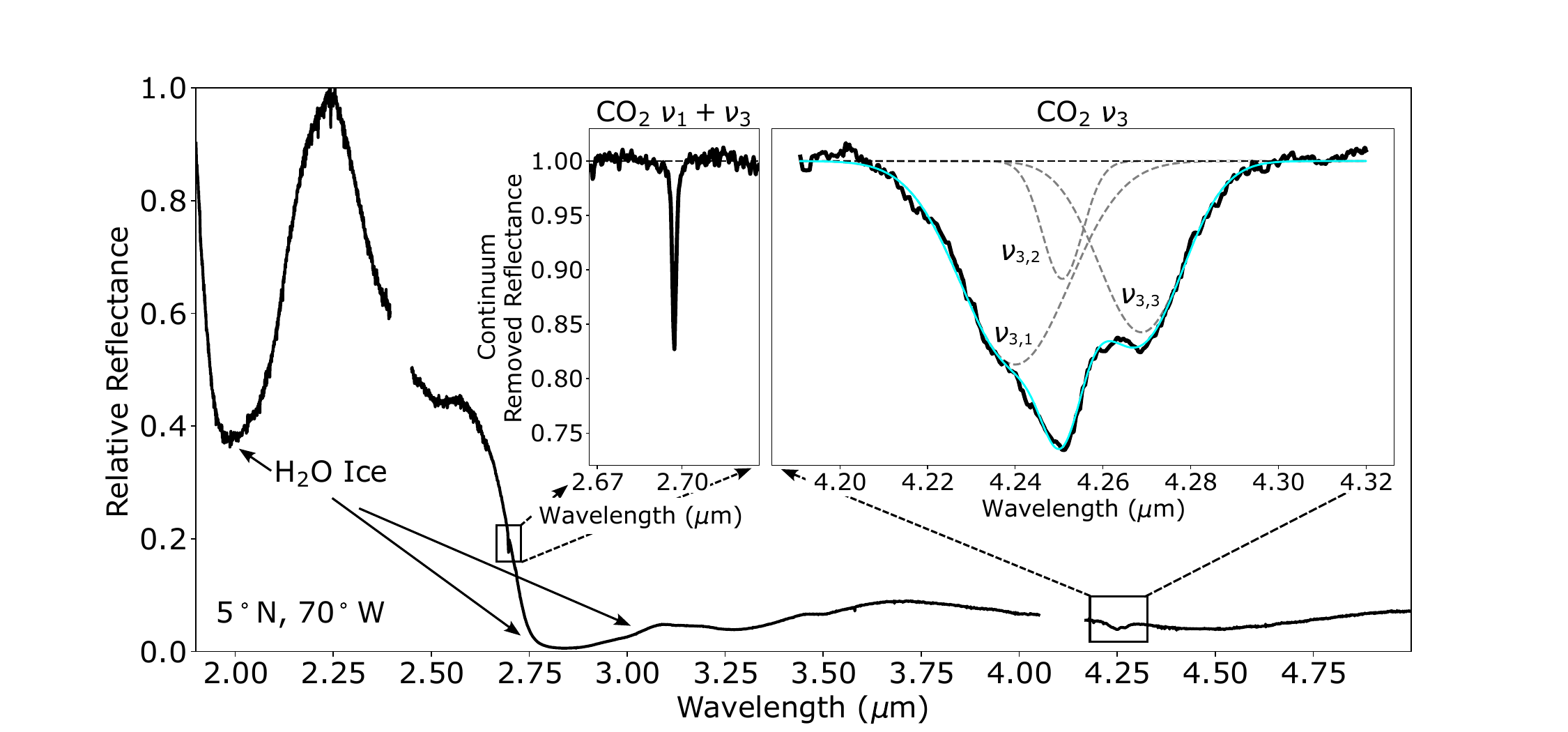}\\
    \caption{Full spectrum of the leading hemisphere spaxel featured in Figures \ref{fig:CO2_maps} and \ref{fig:com_spectra}, with the CO$_2\ \nu_1+\nu_3$ and CO$_2\ \nu_3$ bands highlighted. The fit for the CO$_2\ \nu_3$ band demonstrates that it can be modeled by a triple-Gaussian feature (with components labeled $\nu_{3,1}$, $\nu_{3,2}$, and $\nu_{3,3}$), with a clear shoulder near 4.240 $\mu$m. Also present are the deep H$_2$O absorption bands at 2.0 and 2.9 $\mu$m and the H$_2$O fresnel peak near 3.1 $\mu$m. Increased water abundance deepens the 2.0 $\mu$m absorption, and the map in Figure \ref{fig:water_map_comparison} is generated by dividing the 2.2 $\mu$m reflectance by the 2.0 $\mu$m reflectance (see \S \ref{sec:spec_distrib}).}
    \label{fig:full_spec}
\end{figure*}

After reduction, we analyzed the CO$_2$ features for each spaxel. First, we assessed the CO$_2\ \nu_1+\nu_3$ combination band (Figure \ref{fig:full_spec}). In order to measure the strength of this band in each spaxel, we removed the continuum from 2.667 to 2.727 $\micron$ with a linear fit, then fit the feature with a symmetric gaussian to determine its band location, depth, and width. We calculated the band area by numerically integrating the continuum-removed spectrum using the Simpson method from Scipy \citep{Cartwright2017}. While the depth and area measurements for the CO$_2\ \nu_1+\nu_3$ band produced qualitatively identical maps, we found the depth measurements to be slightly less influenced by noise and residual data spikes (which sometimes impacted the width and thus the band area of this narrow band), producing slightly less noisy maps than the band area. We thus map the combination band using its depth in Section \ref{sec:spec_distrib}.

The G395H spectra contain the $\nu_3$ asymmetric stretch fundamental band of CO$_2$ (Figure \ref{fig:full_spec}). To characterize the $\nu_3$ band at each spaxel, we again fit and removed the continuum (from 4.19-4.32 $\micron$) with a first order polynomial. We measured the band area of the $\nu_3$ absorption by integrating the continuum-removed result. However, as the CO$_2\ \nu_3$ feature has two clearly defined minima near 4.25 $\micron$ and 4.27 $\micron$ \citep{Trumbo2023, Villanueva2023} and in some cases a shoulder around 4.240 $\mu$m, we explored several ways of fitting and measuring to characterize possible trends. We found that although using two Gaussian components (whether symmetric, asymmetric, or a combination of both) resulted in a poor fit and substantial residuals near the 4.240-$\micron$ shoulder for many spaxels, using a combination of three symmetric Gaussian components improved the overall fit substantially (Figure \ref{fig:full_spec}). Thus, we label the shortest wavelength component $\nu_{3,1}$, the middle wavelength component $\nu_{3,2}$, and the long wavelength component $\nu_{3,3}$. The shoulder visible in the CO$_2\ \nu_3$ band near 4.240 $\micron$ corresponds to the $\nu_{3,1}$ Gaussian component, while the two minima near 4.25 $\micron$ and 4.27 $\micron$ correspond to the $\nu_{3,2}$ and $\nu_{3,3}$ Gaussian components, respectively.

To ensure more robust fits, we also constrained the location, width, and depth of each Gaussian component. We chose the bounds of each parameter by first running the fitting algorithm with no constraints and creating a histogram of all of the fit parameters for each spaxel (see Figure \ref{fig:histograms} in Appendix \ref{appendix:bounds}). Then, we constrained the bounds such that the few spurious outliers in the initial fitting would be excluded. In addition, we fixed the location of the $\nu_{3,1}$ component at 4.240 $\micron$ because its location had a large, non-systematic scatter, likely a result of its minimum rarely being visible. We similarly fixed the widths (FWHM) of the $\nu_{3,1}$ and $\nu_{3,2}$ components at 0.029 and 0.011 $\micron$. These constraints on the model produced more coherent surface maps at the cost of a small decrease in fitting accuracy. Additional details are included in Appendix \ref{appendix:bounds}.

The resultant fits reliably track the variations in the 4.25 $\micron$ and 4.27 $\micron$ components, but show small deviations from the overall $\nu_3$ band shape, suggesting additional complexity beyond our simple model (e.g., asymmetry, potential additional components). However, we judged that degeneracies resulting from the substantial overlap between the assumed band components would make more complex models too poorly constrained to reliably reveal real variations in the band components. Indeed, we found that fitting the feature with three Gaussians yielded a 50$\%$ reduction in the residual root-mean-square error (RMS) as compared to a two-Gaussian model, while increasing the number of Gaussians beyond three yielded little improvement in the residual RMS. This trend suggests that the CO$_2\ \nu_3$ feature on Europa is well-modeled by three Gaussian components. 

Nevertheless, there are still degeneracies between the depth of each Gaussian and the width of their neighboring components in a three-Gaussian model, particularly when all three minima are not clearly observable in a given spaxel's spectrum (see additional discussion in Appendix \ref{appendix:degeneracies}). We emphasize that we cannot say if the three Gaussian components we have modeled correspond to distinct states of CO$_2$, and we simply treat the model as a parameterization to reveal trends in the band shape and position. Regardless, although it is unclear whether each component corresponds to a distinct state of CO$_2$, we can use our model to fit the observables apparent in the data---the relative strengths of the short-wavelength ($\leq$ 4.25 $\micron$) and long-wavelength ($\sim$4.27 $\micron$) components and wavelength shifts of the clearly defined minima near 4.25 $\micron$ and 4.27 $\micron$.

\subsection{Spatial Mapping}

In order to map individual band measurements across the surface of Europa, we calculated the geographic coordinates and boundaries of each spaxel in the IFU images. We retrieved the angular diameter, central longitude, and central latitude of Europa's disk at the time of each observation from JPL Horizons. We then located Europa's centroid by moving a circular aperture of Europa's angular diameter across each integrated IFU image and finding the position that encapsulated the greatest flux. Next, we rotated the 2-D images about the centroid so that Europa's north pole was facing upwards. Finally, we calculated the coordinate of each spaxel using the ephemeris and geometric information provided by JPL horizons. This allowed us to freely translate between surface and image coordinates, which we used to overlay a coordinate grid and large scale chaos terrain outlines from \cite{Leonard2024} onto our maps. Maps presented in Section \ref{sec:results} and Appendix \ref{appendix:map_components} do not include both instances of repeat geometries, though we note that analysis of duplicate geometries between program 9230 and the earlier programs produced near-identical results. Such strong agreement between repeat geometries, in addition to the the overall spatial coherence of our maps and the consistency of overlapping regions covered by different viewing geometries, demonstrate that our results are insensitive to issues such as noise, viewing geometry effects, or the documented NIRSpec undersampling artifacts \citep[e.g., ][]{Law2026}, all of which increase near the limbs.

\section{Results} \label{sec:results}

We observe clear signatures of CO$_2$ across the entirety of Europa's surface, though the strength and positions of the CO$_2$ bands exhibit spatial variations. In order to provide constraints on the CO$_2$ abundance and inform future laboratory experiments seeking to study CO$_2$ at Europa-like conditions, we follow the methodology of \cite{Hand2007} and \cite{Hand2013} to estimate the approximate CO$_2$ concentration on Europa. We first convert our reflectance spectra to absorbance vs. wavenumber. Then, using the temperature-dependent band strength of $A_{CO_2\ \nu_3}=7.4\times10^{-17}$ cm mol$^{-1}$ at 100 K from \cite{Gerakines1995}, an H$_2$O density of $3\times10^{22}$ mol cm$^{-3}$, and an optical depth of 50 $\micron$ \citep{Hand2013}, we integrate the absorbance and calculate the CO$_2$ concentration by number relative to water. We estimate a median CO$_2$ concentration on Europa of $\sim$0.023$\%$ relative to H$_2$O, but our estimates range from $\sim$0.008$\%$ on the trailing hemisphere to $\sim$0.064$\%$ on the leading and sub-Jovian hemispheres near Tara and Powys Regiones. These estimates do not take into account the presence of non-ice materials, changing water ice abundance across the surface, surface porosity, or potentially variable optical path length. Thus, these should be considered order of magnitude estimates that report the approximate amount of CO$_2$ on the surface in order to inform future laboratory experiments seeking to replicate Europa's surface environment.

\subsection{Spatial Distribution of CO$_2$} \label{sec:CO2_dist}

\begin{figure*}
    \centering
    \includegraphics[width=0.97\linewidth]{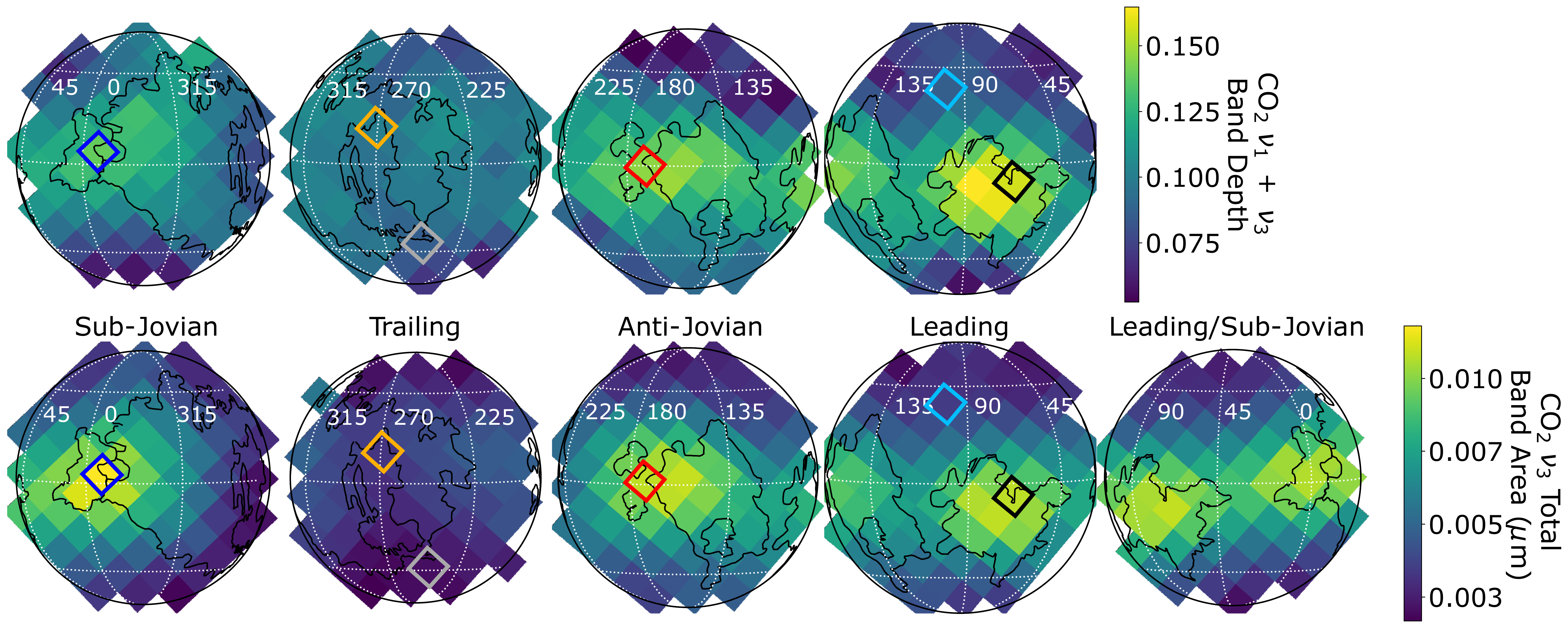}\\
    \caption{Chaos terrain is outlined in black, while meridians are labeled. The indicated parallels have latitudes of 45$^{\circ}$ South, 0$^{\circ}$, and 45$^{\circ}$ North for the bottom, middle and top lines, respectively. The colored squares correspond to the colored spectra in Figure \ref{fig:com_spectra}. For each CO$_2$ band, we use a uniform color scale across all hemispheres to enable direct comparison between geometries. \textbf{Top:} The fitted depth of the CO$_2\ \nu_1+\nu_3$ combination band across Europa's surface. While strongest at the chaos regions, the feature is especially prominent at Tara Regio on the leading hemisphere. There does not appear to be an association between chaos terrain and the  CO$_2\ \nu_1+\nu_3$ feature on the trailing hemisphere. \textbf{Bottom:} The total band area of the CO$_2\ \nu_3$ asymmetric stretch band. This feature has a much stronger association with the chaos terrain, and is most concentrated near the equator. The CO$_2\ \nu_3$ is much weaker on the trailing hemisphere. \textbf{Both:} These full surface maps suggest that Europa's CO$_2$ is endogenically derived, but that some process (possibly preferential charged particle bombardment) either precludes or preferentially removes trapped CO$_2$ on the trailing hemisphere.}
    \label{fig:CO2_maps}
\end{figure*}

In order to constrain the origin of Europa's CO$_2$, we create maps for the total band area of the CO$_2\ \nu_3$ feature and the band depth of the CO$_2\ \nu_1+\nu_3$ feature (Figure \ref{fig:CO2_maps}). Our results show that the association between all CO$_2$ bands and large-scale geologic terrains on Europa extends beyond the association with Tara Regio and tentative association with Powys Regio seen previously from leading-hemisphere data \citep{Trumbo2023, Villanueva2023} or interpreted from spectral decomposition modeling \citep{Yoffe2026}. We find that both CO$_2$ bands are strongest within the low-latitude large-scale mottled and low-relative-brightness chaos terrain (as mapped by \cite{Leonard2024} and outlined in black in Figure \ref{fig:CO2_maps}) across the leading, sub-Jovian, and anti-Jovian sides. The association between CO$_2$ and low-latitude chaos is especially clear from the leading/sub-Jovian geometry (centered at 38$\degree$W), which exhibits enhanced $\nu_3$ band strengths in Tara Regio (mottled chaos region centered near 75$\degree$W) and the outlined portion of Annwn Regio (low-relative-brightness chaos) near the sub-Jovian point (0$\degree$N, 0$\degree$W), with a notable decrease in strength between these two regions. This additional geometry covering Tara Regio reaffirms that the observed CO$_2$ distribution is physical, and does not result from instrument systematics or viewing geometry effects. The anti-Jovian geometry also solidifies the tentative association between CO$_2$ and Powys Regio (mottled chaos centered at 145$\degree$W) noted in previous leading-hemisphere observations \citep{Trumbo2023, Villanueva2023, Cartwright2025,Yoffe2026}, though our maps indicate that CO$_2$ is most concentrated in the western portion of Powys Regio near the anti-Jovian point (0$\degree$N, 180$\degree$W). While the CO$_2$ absorptions are of comparable strength between mottled and low-relative-brightness chaos, the high-relative brightness chaos terrain mapped by \cite{Leonard2024} at higher latitudes shows weaker absorption, suggesting at least some compositional variability across chaos classifications. Overall, the robust widespread associations we observe between CO$_2$ and low-latitude chaos regions, where subsurface material may have been emplaced onto the surface \citep[e.g., ][]{Greenberg1999, Collins2000, Pappalardo2004, Collins2009, Schmidt2011, Michaut2014, Chivers2023, Daubar2023}, strengthens the idea that Europa's CO$_2$ reflects an internal source of carbon and relates to the subsurface chemistry.

However, in stark contrast to the leading side, we find that the CO$_2$ bands are weaker on Europa's trailing hemisphere and show no association with large-scale chaos terrain and CO$_2$. The relative weakness of the CO$_2$ bands on the trailing hemisphere and the lack of correspondence to the trailing-side chaos terrain suggest that processes distinct from those on the leading side are controlling the trailing CO$_2$ abundance and distribution. We discuss possible explanations related to strong particle irradiation of the trailing hemisphere in Sections \ref{sec:13C} and \ref{sec:trailing_hem}.

Like the $\nu_3$ band, the CO$_2 \ \nu_1+\nu_3$ combination band is generally strongest in Tara Regio, Powys Regio, and the western portion of Annwn Regio. However, the distributions of the two bands are distinct in some aspects. First, with the exception of Tara Regio, the association between the combination band and chaos terrain is somewhat weaker than it is for the $\nu_3$ band, which shows comparable strengths across all of the low-latitude chaos beyond the trailing side. Instead, the $\nu_1+\nu_3$ combination band is uniquely strongest in Tara Regio and appears slightly less concentrated at the equator across all hemispheres. Secondly, the combination band is not as weakened on the trailing hemisphere as the $\nu_3$ band is. The observed differences between the bands may relate to both the reasons behind the weaker CO$_2$ absorption on the trailing side and the phase(s) of the trapped CO$_2$ itself.

\subsection{CO$_2$ Spectral Variations} \label{sec:spec_distrib}

\begin{figure}
    \centering
    \includegraphics[width=1\linewidth]{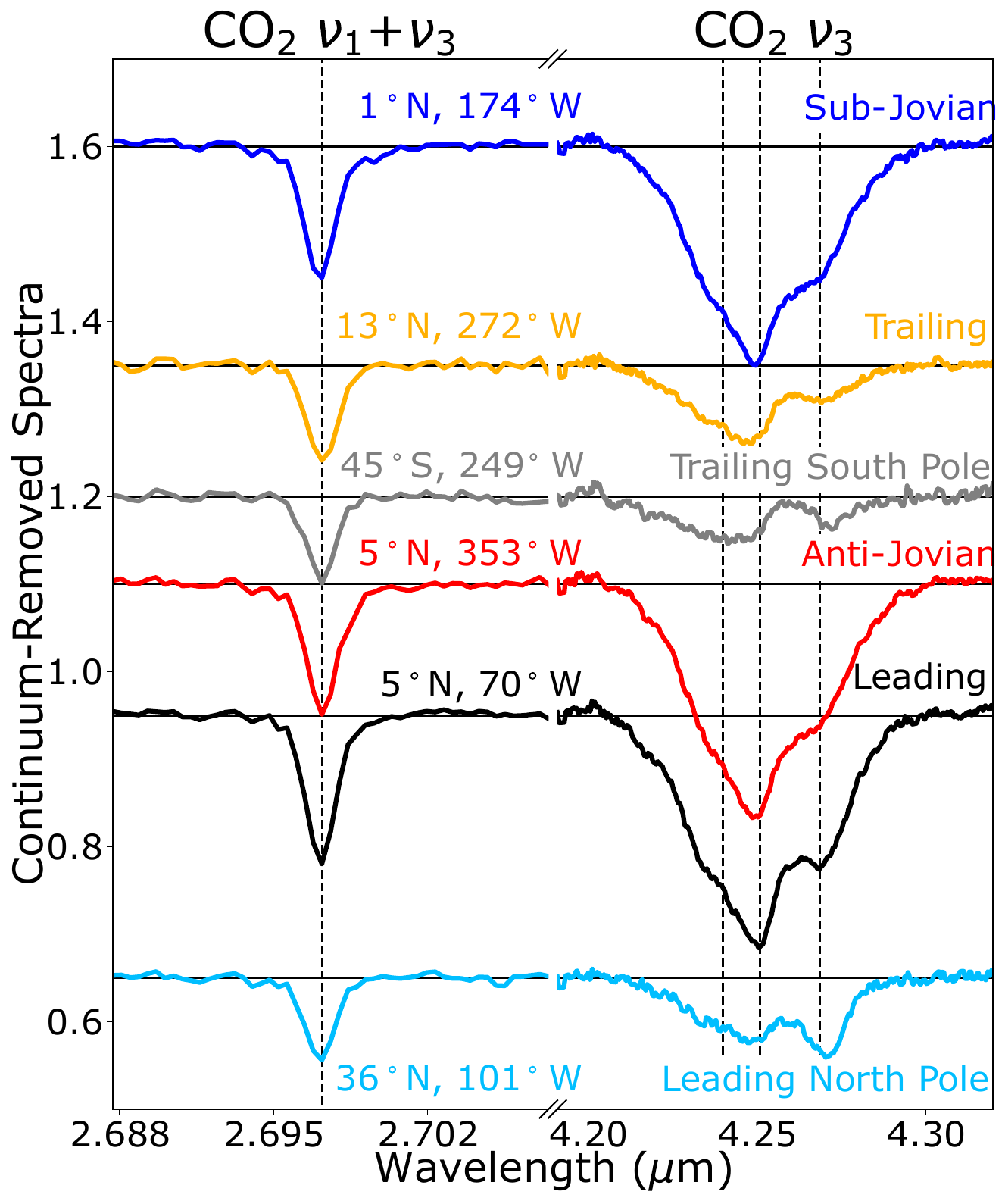}
    \caption{Spectra extracted from the spaxels highlighted in Figure \ref{fig:CO2_maps}. The CO$_2\ \nu_3$ feature varies significantly across the surface in band strength, minima locations, and overall shape. The 4.27 $\mu$m minimum becomes more dominant relative to the 4.25 $\micron$ minimum in icier terrain, such as the leading and trailing poles, suggesting a relationship with H$_2$O ice. Meanwhile, the CO$_2\ \nu_1+\nu_3$ feature remains remarkably consistent across the surface, and only changes in depth. This suggests that the CO$_2\ \nu_1+\nu_3$ band on Europa is not as affected by surface composition or terrain type as the CO$_2\ \nu_3$ band. The dashed vertical lines are located at 2.697, 4.240, 4.251, and 4.269 $\mu$m. }
    \label{fig:com_spectra}
\end{figure}

Changes in the shapes or wavelength positions of the CO$_2$ bands relative to other aspects of the surface, such as irradiation flux, compositional context, and temperature, may provide clues as to how the CO$_2$ is hosted and stabilized on the surface. We thus assess the spectra for any shifts or changes to the observed combination and $\nu_3$ CO$_2$ bands and find that they exhibit some contrasting behavior.

While the overall strength of both bands co-vary with each other, the $\nu_1+\nu_3$ combination band exhibits a consistent band shape and position at $2.697 \pm 0.0002\ \micron$\footnote{This is the standard deviation of all measurements.} across the entire surface (Figure \ref{fig:com_spectra}), which is consistent with previous observations \citep{Villanueva2023}, as well as laboratory experiments \citep{Sandford1990} of crystalline CO$_2$, though pure crystalline CO$_2$ is an implausible explanation due to its instability at Europa's surface conditions \citep{Fray2009, Carlson2009}. In contrast, the $\nu_3$ band shape and strength varies substantially with geographic location (Table \ref{tab:band_locs}, Figure \ref{fig:com_spectra}). The consistency of the combination band suggests that it is either associated with the same trapping mechanism or host material across the entire surface and insensitive to temperature, or that the band shape and location are comparatively insensitive to the exact CO$_2$ phase. It may also be possible that the different trends between bands are indicative of some depth variation in composition, as each band originates from a different depth below the surface. However, this variation would have to have recently occurred as impact gardening is thought to overturn the optically sensed layer on timescales of decades \citep{Cooper2001,Carlson2009,Costello2021}, likely erasing any depth-dependent heterogeneities in the optical layer unless they are formed on short timescales.

\begin{deluxetable*}{cccc}
\startdata
\\
    & & \textbf{Median} $\bm{\nu_{3,2}}$ & \textbf{Average} $\bm{\nu_{3,3}}$\\
    &\textbf{Hemisphere} & \textbf{Position} $\bm{(\micron)}$ & \textbf{Position} $\bm{(\micron)}$\\
    \hline 
    &Sub-Jovian & 4.249 (4.249,4.250) &4.268 (4.265,4.272)  \\
    &Trailing & 4.249 (4.246,4.251) & 4.271 (4.268,4.273)\\
    &Anti-Jovian & 4.250 (4.249,4.251) & 4.269 (4.265,4.271) \\
    &Leading & 4.251 (4.250,4.252) & 4.269 (4.268,4.271)\\
\enddata
\caption{The median band position of the CO$_2\ \nu_{3,2}$ and $\nu_{3,3}$ Gaussian components on each hemisphere, with the minimum and maximum observed single-spaxel values listed within parentheses. The fitting uncertainty on these measurements is on the order of 0.0002 $\micron$. The CO$_2\ \nu_1+\nu_3$ combination band maintains a constant location of 2.697 $\micron$ across the entire surface, while we fixed the location of the CO$_2\ \nu_{3,1}$ Gaussian component at 4.240 $\micron$ because its peak is not visible in the spectra and it did not appear to shift when we placed no bounds on our fitting algorithm. A map of the  CO$_2\ \nu_{3,2}$ and $\nu_{3,3}$ Gaussian component locations can be seen in Figure \ref{fig:feat_2_loc} in Appendix \ref{appendix:map_components}.}
    \label{tab:band_locs}
\end{deluxetable*}

The spatial variability in the complex $\nu_3$ band provides more clues as to how Europa's low concentration of CO$_2$ is hosted in the surface, as demonstrated in Figure \ref{fig:com_spectra}. We find that the shoulder at 4.240 $\micron$, which we refer to as $\nu_{3,1}$, appears most distinct at low latitudes on the leading hemisphere, but is still visible at similar latitudes on the sub- and anti-Jovian sides. At the high latitudes and on the trailing side, the $\nu_{3,1}$ shoulder is not distinctly visible, possibly resulting from a blue-shift of the $\nu_{3,2}$ minimum and convolution with that component (Figure \ref{fig:com_spectra}).

The longest-wavelength component (near 4.27 $\micron$), which we refer to as the $\nu_{3,3}$ band, exhibits the largest wavelength shifts ranging from 4.265 $\micron$ on the sub and anti-Jovian hemispheres to 4.273 $\micron$ on the trailing hemisphere. Across the low-latitudes of the sub and anti-Jovian sides, the $\nu_{3,3}$ minimum becomes a shoulder on the overall band, rather than a clearly defined minimum, likely reflecting a blue-shift in that component (see Appendix \ref{appendix:map_components}). Across the leading and trailing sides and at the high latitudes, however, the $\nu_{3,3}$ band is defined. It also exhibits clear trends with latitude, shifting to longer wavelengths with increasing latitude and decreasing temperature. It is not clear if temperature history, surface composition, matrix environment, radiation environment, or other factors are responsible for these wavelength shifts, but comparison to other icy moons and laboratory experiments may provide insight.

There is also an association between latitude and the relative depths of the CO$_2\ \nu_3$ minima. At low latitudes, the 4.25 $\micron$  minimum (representing a convolution of the $\nu_{3,1}$ and $\nu_{3,2}$ bands at that wavelength) has a greater depth than the $\nu_{3,3}$ minimum, regardless of longitude. However, across much of the colder, icier upper latitudes, the $\nu_{3,3}$ band becomes more dominant than the shorter-wavelength $\nu_{3,1}$ and $\nu_{3,2}$ components, as noted by \citet{Trumbo2023} for the leading hemisphere. This change in the relative $\nu_3$ depths could be related to temperature, irradiation difference, or trapping material, as the high latitudes are colder \citep[e.g. ][]{Spencer1999, Trumbo2018alma}, may receive lower electron fluxes \citep[e.g., ][]{Nordheim2018}, and are icier \citep[e.g. ][]{Brown2013, King2022Europa, Grundy2007} than their low-latitude counterparts. 

\begin{figure*}
    \centering
    \includegraphics[width=0.97\linewidth]{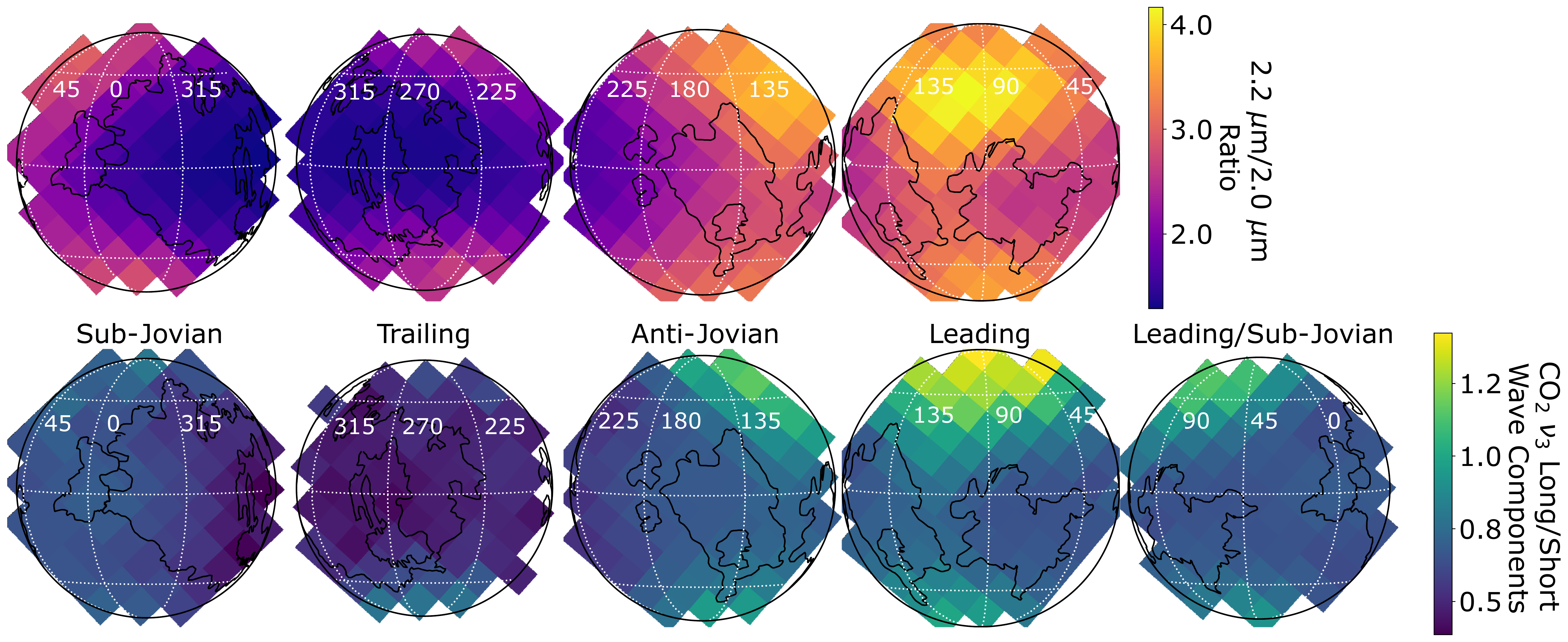}
    \caption{\textbf{Top:} Map of 2.2 to 2.0 $\mu$m reflectance ratio, which is a rough proxy for water ice abundance. \textbf{Bottom:} Map of the CO$_2\ \nu_3$ 4.27/4.25 $\micron$ minimum depth ratio. This closely resembles the proxy water ice map in the top panel (global R=0.85, leading R=0.82, trailing R=0.57), and suggests that Europa's CO$_2$ may be sensitive to H$_2$O content, although the exact mechanism is unknown. This map produces the same result as dividing the $\nu_{3,3}$ depth by the sum of the $\nu_{3,1}$ and $\nu_{3,2}$ depths because both of these Gaussian components contribute to the observed 4.25 $\micron$ minimum.}
    \label{fig:water_map_comparison}
\end{figure*}

To investigate a potential relationship between CO$_2$ and water-ice content, we map a proxy for Europa's water-ice abundance in Figure \ref{fig:water_map_comparison}. The exact physical and chemical state of H$_2$O on Europa's surface is not fully constrained, and likely varies regionally between crystalline and amorphous ice and includes frozen salts and hydrated minerals in varying states of hydration \citep[e.g.,][]{Fischer2015, Ligier2016, Fischer2017, harris2020array, Cartwright2025}. Nonetheless, following \citet{Brown2013}, we use the 2.2/2.0 $\mu$m reflectance ratio to produce a qualitative map of the strength of the 2.0 $\micron$ water band as this ratio is largely insensitive to ice crystallinity \citep{Carlson2009}, and the 2.2/2.0 $\mu$m ratio has been shown to be qualitatively consistent with water ice distributions derived by other methods \citep{Grundy2007, Carlson2009, Brown2013, Fischer2015, Ligier2016, King2022Europa}. This ratio is not intended to distinguish between different water-ice states or properties, but rather to trace the approximate relative distribution of H$_2$O abundance/purity across Europa's surface, allowing broad comparison with the CO$_2$ distribution. Figure \ref{fig:water_map_comparison} compares the resulting water ice maps to maps of the ratio of the long and short-wavelength components of the $\nu_3$ band, which we calculate by dividing the band depth at the $\nu_3$ minimum near 4.27 $\micron$ by the band depth at the $\nu_3$ minimum near 4.25 $\micron$, as measured from our combined Gaussian fit, which reliably reproduces both observed local minima. As this metric uses depths to the local minima in the $\nu_3$ band rather than measurements of individual Gaussian components in our three-component model, it is not very sensitive to the degeneracies associated with modeling overlapping components. Nevertheless, this metric produces essentially identical results to dividing the depth of the modeled $\nu_{3,3}$ Gaussian by the sum of the modeled $\nu_{3,1}$ and $\nu_{3,2}$ Gaussians because the minimum at 4.25 $\micron$ can be modeled by convolving the $\nu_{3,1}$ and $\nu_{3,2}$ bands together.

We find that the depth ratio of the long to short-wavelength components of the CO$_2\ \nu_3$ band closely follows the water ice distribution, with stronger ratios corresponding to icier terrain. With a global Pearson correlation coefficient of 0.85 (leading R=0.82, trailing R=0.57) between the CO$_2$ $\nu_{3}$ component depth ratio and the 2.2/2.0 $\mu$m ratio, one might interpret such a correspondence to suggest that the CO$_2\ \nu_{3,3}$ band may be due to CO$_2$ trapped in water ice, especially as the band location of the $\nu_{3,3}$ minimum in icy terrain redshifts toward the $\nu_3$ location of CO$_2$ in H$_2$O-CO$_2$ mixtures \citep[e.g. ][]{Sandford1990, Galvez2008, ProtopapaEtAl2024}. However, as we will discuss in Section \ref{sec:discussion}, Europa's CO$_2\ \nu_1+\nu_3$ band does not resemble that of CO$_2$ in water ice \citep{Sandford1990, Bernstein2005, ProtopapaEtAl2024}, which presents a major issue with such an interpretation. It is thus unclear what precisely the correlation between water ice and the CO$_2$ $\nu_{3}$ component ratio means in terms of the state of the CO$_2$. We discuss this further in Section \ref{sec:discussion}.

\subsection{$^{13}$CO$_2$}\label{sec:13C}

\begin{figure*}
    \centering
    \includegraphics[width=0.95\linewidth]{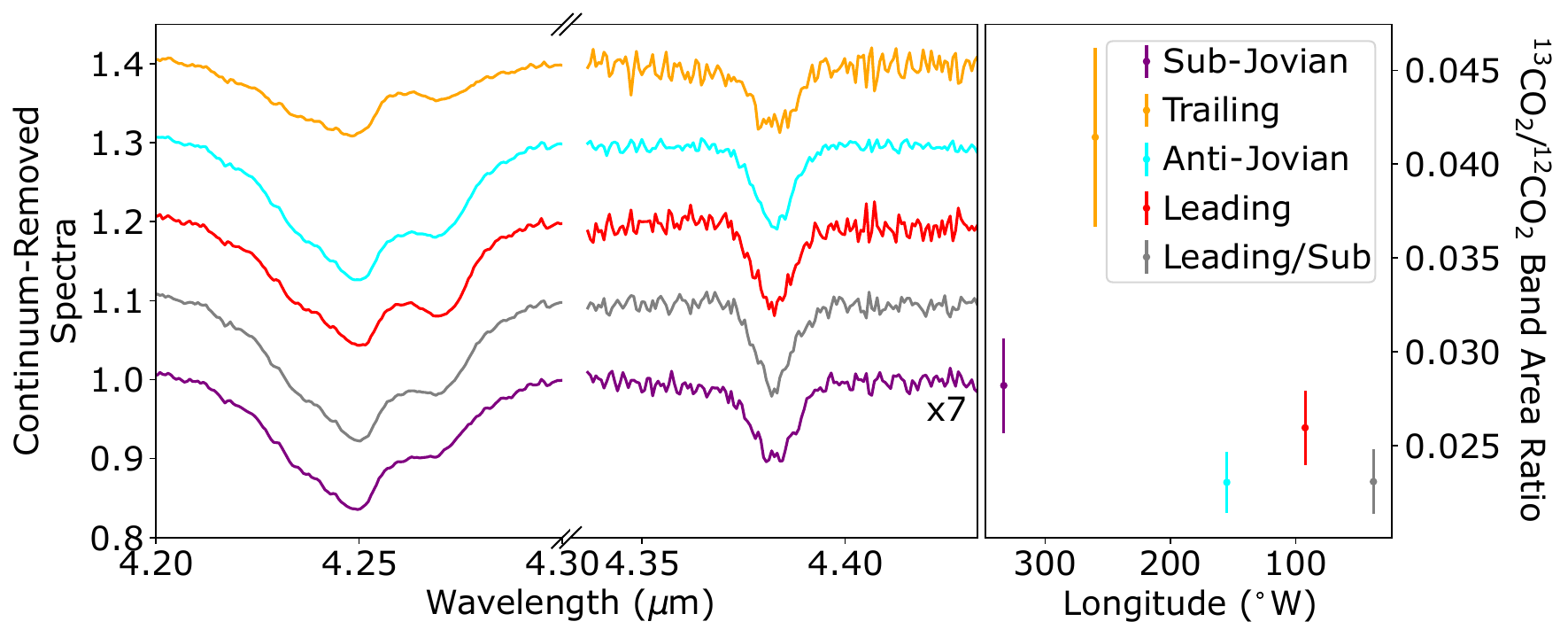}
    \caption{\textbf{Left:} Split-axis figure with the hemisphere-averaged $^{12}$CO$_2\ \nu_3$ and $^{13}$CO$_2\ \nu_3$ absorption features. \textbf{Right:} The $^{13}$CO$_2$/$^{12}$CO$_2$ band area ratios across all four hemispheres. The trailing hemisphere is somewhat enhanced in its ratio compared to the other hemispheres, though the cause for this enhancement remains unclear.}
    \label{fig:CO213}
\end{figure*}

We also detect the $\nu_3$ band of $^{13}$CO$_2$ (Figure \ref{fig:CO213}) at 4.383 $\micron$ on all hemispheres of Europa, which is consistent with previous observations of the leading hemisphere \citep{Villanueva2023,Cartwright2025}. Similar to the $\nu_1\ +\ \nu_3$ band, the $^{13}$CO$_2\ \nu_3$ band does not change position and does not weaken as much on the trailing hemisphere as the $\nu_3$ band of $^{12}$CO$_2$ does. In addition, the $^{13}$CO$_2\ \nu_3$ absorption on Europa appears as a single symmetric Gaussian but is broader than $^{13}$CO$_2$ in crystalline CO$_2$ ice \citep{Sandford1990}. The naturally occurring $^{13}$CO$_2$ band is typically narrower than the $^{12}$CO$_2$ band because the vibration is decoupled from neighboring $^{12}$CO$_2$ molecules (\cite{Sandford1990}, \cite{Falk1987}). Indeed, while the $^{13}$CO$_2$ band position that we report is consistent with segregated crystalline CO$_2$ within H$_2$O ice \citep{He2018}, our observed band is much broader than that of segregated CO$_2$ and we see no signs of the broad, red-shifted $^{13}$CO$_2$ $\nu$$_3$ component also seen in the CO$_2$-H$_2$O mixtures of \cite{He2018}. We suggest that it is possible that the relatively weak $^{13}$CO$_2$ band on Europa is made up of multiple narrow, unresolved components.

We also measure the  $^{13}$CO$_2$/$^{12}$CO$_2$ band area ratio. While it is unclear if this is reflective of the true $^{13}$C/$^{12}$C isotopic ratio, particularly for CO$_2$ hosted in unknown materials, we report the band ratios for comparison to those of other icy bodies and to inform future laboratory work. In addition, it is possible that changes in the $^{13}$CO$_2$/$^{12}$CO$_2$ band area ratio could provide clues to the trapping conditions or associated surface processes that govern the state and abundance of CO$_2$ across Europa's surface. In order to characterize the $^{13}$CO$_2$/$^{12}$CO$_2$ band area ratio, we average all spaxels from each geometry (including data from both programs 4023 and 9230 for duplicate geometries) to obtain high-signal-to-noise full-disk spectra of the $^{13}$CO$_2$ feature for all four hemispheres. Though the result is low-noise, this process results in full-disk spectra with repeated systematics (below the level of the $^{13}$CO$_2$ band) across all hemispheres (Appendix \ref{appendix:E}, Figure \ref{fig:13CO2_systematics}). To obtain the best $^{13}$CO$_2$ measurements, we remove the remaining systematics in each full-disk spectrum using those measured in the other hemispheres. We first produce an average of all continuum-removed spaxels from all hemispheres, except the one being evaluated. We then fit the $^{13}$CO$_2$ feature of this averaged reference spectrum with a Gaussian and divide the spectrum by the fit to remove the band, leaving only the systematic signal in the vicinity of the $^{13}$CO$_2$ band. Then, we divide the continuum-removed full-disk spectrum of the hemisphere being evaluated by this systematic signal and repeat this process for the other hemispheres. We then integrate the band area of both the $^{12}$CO$_2\ \nu_3$ and $^{13}$CO$_2\ \nu_3$ features to find band-area ratios for each hemisphere (Figure \ref{fig:CO213}), calculating 1-$\sigma$ uncertainties using standard error propagation methods. This method delivers similar band area ratios compared to when we do not remove the systematics, but with smaller and more reliable errors.

We find $^{13}$CO$_2$/$^{12}$CO$_2$ band-area ratios of 0.026 $\pm\ 0.002$ for the leading side,  0.043 $\pm\ 0.005$ for the trailing side, 0.024 $\pm\ 0.002$ for the anti-Jovian side, and 0.028 $\pm\ 0.003$ for the sub-Jovian side, which equates to a global average of 0.027 $\pm\ 0.003$ when averaging all spaxels. Our measurements are similar to the previous value of 0.021 for Europa's leading hemisphere \citep{Villanueva2023} and similar to the Io-subtracted ratios (0.034 $\pm$ 0.005 for the leading and 0.025 $\pm$ 0.003 for the trailing) measured for Callisto \citep{cartwright2024}, though \cite{cartwright2024} also report larger measurements influenced by a possible artifact that make any comparison with Callisto somewhat ambiguous. Regardless, the implications of comparisons between the $^{13}$CO$_2$/$^{12}$CO$_2$ band-area ratios across the icy Galilean satellites will be unclear until the CO$_2$ states and trapping mechanisms on the moons are better understood.

Curiously, Europa's trailing hemisphere appears to have a higher $^{13}$CO$_2$/$^{12}$CO$_2$ band-area ratio than the other hemispheres. It is unclear what causes this enhanced ratio on the trailing side, particularly as the physical state(s) and host material(s) are still unidentified. While one could interpret the elevated band area ratio we observe on the trailing hemisphere to potentially reflect mass-dependent fractionation during removal of CO$_2$ (associated with the overall lower band strengths on this hemisphere), we suspect that the mere $2\%$ mass difference between $^{13}$CO$_2$ and $^{12}$CO$_2$ would result in very little fractionation and make this explanation unlikely.

\section{Discussion} \label{sec:discussion}

\subsection{Origin of the CO$_2$}\label{sec:CO2_origin}

The concentration of CO$_2$ in Europa's low-latitude chaos terrain on the leading, anti-Jovian, and sub-Jovian hemispheres suggests an endogenic origin, rather than one related to exogenic delivery by impacts or radiolytic production from meteoritic precursors. If Europa's CO$_2$ were delivered by meteorites or produced by the irradiation of carbon-bearing meteoritic material, one would instead expect a distribution that follows that of the delivered material, the radiation intensity, or both. The leading hemisphere is predicted to receive the highest micrometeorite flux \citep{Bottke2013,Carlson2009,Zahnle1998}, but the delivered distribution is not expected to follow endogenic geology. Irradiation by energetic ions is expected to range from trailing to polar enhancements to nearly uniform bombardment, depending on mass and energy \citep{Nordheim2022}, while electrons are predicted to bombard in two low-latitude lenses centered on the leading and trailing points \citep{Paranicas2001,Paranicas2009,Nordheim2018}. The association of CO$_2$ with low-latitude large-scale chaos is thus more naturally explained by processes related to subsurface exchange through the ice shell \citep[e.g., ][]{Greenberg1999, Collins2000, Pappalardo2004, Collins2009, Schmidt2011, Michaut2014, Chivers2023, Daubar2023}. However, we cannot rule out the possibility that the CO$_2$ is sourced elsewhere and migrates across the surface---as has been suggested for Iapetus \citep{PalmerBrown2008}---becoming preferentially trapped within the chaos terrain over time. However, if this were the case, one might expect CO$_2$ to migrate to cold polar regions and not low latitude chaos terrain, unless some chaos-specific composition or microstructure \citep[e.g.,][]{Trumbo2023, ThelenEtAl2024, Cartwright2025, Yoffe2026} more effectively captures the CO$_2$ relative to icier regions. Yet, the surface components known to be enhanced in these chaos regions, such as sodium chloride and crystalline H$_2$O \citep{Trumbo2019, Trumbo2022, Cartwright2025}, are not currently understood to trap CO$_2$ better than other materials (e.g., the amorphous H$_2$O present across much of Europa's surface \citep{HansenMcCord2004, Carlson2009}) and we thus favor an endogenic interpretation for the CO$_2$ distribution.

While the geography of Europa's CO$_2$ suggests that its constituent carbon is endogenically sourced, it is unclear if the CO$_2$ itself is endogenic. Indeed, one possibility is that endogenic carbonates or organics were delivered to the surface in Europa's chaos terrain and converted into CO$_2$ through radiolytic reactions involving the radiolysis of H$_2$O. Laboratory experiments have shown that this is possible \citep[e.g., ][]{Gomis2005,Hand2012, Pandya2026inpress}, and a similar process has been theorized for Callisto \citep{Hibbitts2000,cartwright2024}. If Europa's carbon arrived to the surface in the form of carbonates or organics, we might expect to see such precursors still present on the surface and thus corresponding absorption bands. However, in agreement with \citet{Trumbo2023}, \cite{Villanueva2023}, and \cite{Cartwright2025}, we see no clear absorption features due to organic molecules (often detected via C-H stretches near 3.3–3.4 $\micron$). We also detect no strong signatures of carbonate salts, like those seen on Ceres, which often exhibit strong bands near 3.4 and 3.9 $\mu$m \citep{Nathues2017, deSanctis2016Ceres, Carrozzo2018Ceres}, although hydrated carbonates have muted features and may be more difficult to detect \citep[e.g., ][]{Bishop2021}. Similarly to \citet{Trumbo2023}, we note a very weak but inconclusive potential absorption near 3.9 $\mu$m close to the NIRSpec detector gap. We thus find no compelling evidence to suggest that the CO$_2$ on the surface is produced from radiolysis of a carbon-bearing precursor, and our data are consistent with the interpretation that the observed CO$_2$ reflects CO$_2$ once dissolved in Europa's internal ocean. However, we emphasize that how readily oceanic CO$_2$ can be transported to the surface and trapped in emplaced materials without being lost remains an open question, and experiments investigating analogs to this process do not so far provide clear matches to the JWST spectra \citep{Chandra2026}. 

\subsection{CO$_2$ Depletion in the Trailing Hemisphere}\label{sec:trailing_hem}

The trailing hemisphere is distinct from the other three in that it exhibits much weaker CO$_2$ absorption---which we suggest may reflect a relative depletion of CO$_2$---and no apparent relationship between CO$_2$ and low-latitude large-scale chaos terrain. The trailing side is also known to be distinct in both irradiation intensity and surface composition, as the preferential charged particle bombardment of the trailing side drives radiolysis involving Iogenic sulfur---creating sulfuric acid hydrate and other sulfur-bearing products---and results in the depletion of water ice via sputtering \citep[e.g., ][]{Paranicas2009, Carlson2009}. Electrons ($<$ 20 MeV) preferentially bombard the trailing side in a low-latitude lens centered near the trailing point \citep{Cooper2001, Paranicas2001, Nordheim2018} while sulfur ions are predicted to bombard both the equator and polar regions, depending on energy \citep{Nordheim2022}. As the CO$_2$ bands we observe on the trailing side are weakest near the trailing point and the poles, it is possible that both of these sources of radiation contribute to the preferential destruction of CO$_2$ on the trailing side.

The presence of sulfur compounds and other contaminants on the trailing hemisphere may also contribute to the observed low CO$_2$ absorption, as these surface components may be less effective at trapping CO$_2$ than pure H$_2$O ice. Additionally, if CO$_2$ or its carbon-bearing precursor material participate in radiolytic reactions or thermal chemistry with contaminants present---as has been seen for sulfur species and oxidants in Europa-like conditions \citep{Loeffler2013, Loeffler2015,  Tribbett2022, Loeffler2016}---the CO$_2$ could be consumed to produce other molecules and thus be depleted.

\subsection{State of the CO$_2$}\label{sec:CO2_state}

\begin{figure}
    \centering
    \includegraphics[width=1\linewidth]{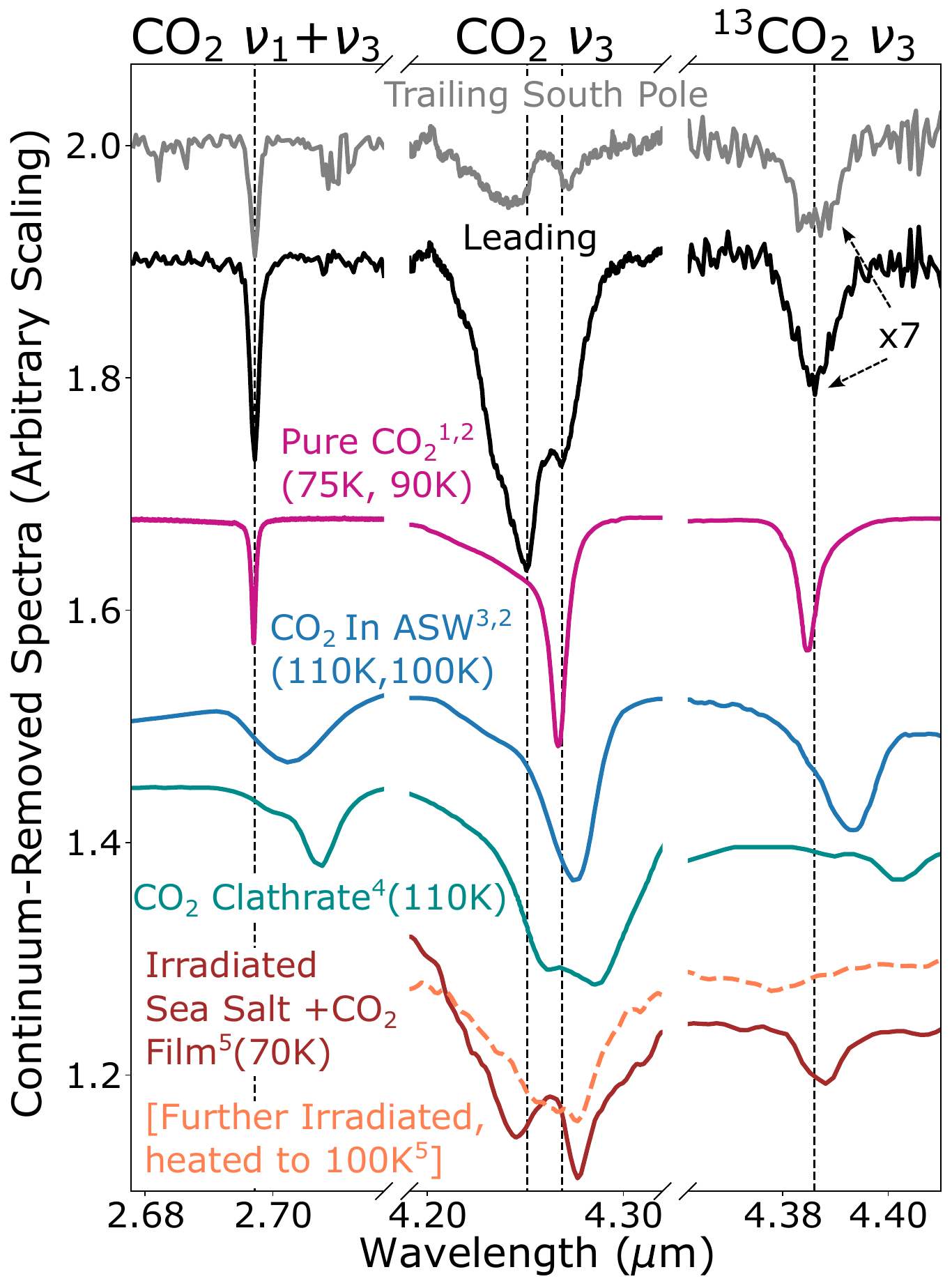}
    \caption{Comparison of Europa spectra (these are the same spectra used in Figure \ref{fig:com_spectra} with colors corresponding to the highlighted spaxels in Figure \ref{fig:CO2_maps}) to representative laboratory spectra of different CO$_2$ phases. The two $^{13}$CO$_2$ spectra are full-hemisphere averages. While there are many mechanisms capable of hosting CO$_2$ and even creating multiple minima within the $\nu_3$ band, none that we have found fully explain Europa's CO$_2$ signatures. The dashed vertical lines are located at 2.697, 4.251, 4.269, and 4.383 $\mu$m. Refs: $^1$\cite{Ehrenfreund1997}, $^2$\cite{Sandford1990}, $^3$\cite{Bernstein2005}, $^4$\cite{Oancea2012}, $^5$\cite{Villanueva2023}.}
    \label{fig:lab_copmparisons}
\end{figure}

The complicated structure of Europa’s CO$_2\ \nu_3$ band leads us to speculate that there may be more than one species hosting CO$_2$. This possibility is supported by comparing the structure of the $\nu_3$ band and the $\nu_1+\nu_3$ combination band. The $\nu_1$ symmetric mode is infrared forbidden but couples with the $\nu_3$ asymmetric mode to form an observable combination band in all laboratory studies that we are aware of (e.g., \cite{Falk1987}; \cite{Bernstein2005}; \cite{Hudson2025}; Burris et al. submitted). Yet, Europa's CO$_2$ combination band does not exhibit corresponding shifts to those of the $\nu_3$ components, suggesting it is decoupled from at least one of multiple CO$_2$ phases. Interestingly, we point out that Saturn’s moons Phoebe and Iapetus (on its leading side) show strong $\nu_3$ bands and no corresponding $\nu_1+\nu_3$ absorption \citep{Brown2025}, suggesting that there may be environments where the combination does not appear. Thus far, no laboratory mixtures comprised of species detected on Europa's surface have produced a robust spectral match to its CO$_2$, and below we give a brief discussion of some of the possible host materials.

Given that the relative strength of the $\nu_{3,3}$ band appears to correlate to icy terrain, it seems reasonable that this component is embedded in H$_2$O ice. However, existing laboratory spectra of amorphous and even partially crystalline ice mixtures, as well as those of CO$_2$ clathrates, do not show good agreement with these absorptions (see Figure \ref{fig:lab_copmparisons} and refs: \cite{Sandford1990}; \cite{Bernstein2005}; \cite{Galvez2008}; \cite{Oancea2012}; \citep{Gudipati2023}; \cite{Schiltz2024}). Indeed, though \cite{Schiltz2024} deconvolve the $\nu_3$ bands observed in their CO$_2$-H$_2$O mixtures at Europa-like temperatures into two Gaussian components (attributed to CO$_2$ molecules embedded in H$_2$O ice and trapped in pores or cracks), the positions of their Gaussian components and the shape and position of their observed $\nu_3$ bands do not match our observations, while the $\nu_1+\nu_3$ region was not investigated. Instead, the similarity of Europa's $\nu_1+\nu_3$ and $\nu_{3,3}$ bands to pure CO$_2$ suggests that there may be another contaminant in the ice that better preserves the CO$_2$’s band shape and position. We note that CO$_2$ appears more symmetric when it is mixed with apolar (CO, O$_2$, N$_2$, etc.) ices (\cite{Ehrenfreund1997}, \cite{Loeffler2005}), as opposed to H$_2$O ice, and thus one possibility is that it could be mixed with both H$_2$O and some radiolytically produced O$_2$ trapped within Europa’s surface ice. Regardless, laboratory experiments that can include both the CO$_2$ $\nu_1+\nu_3$ and $\nu_{3}$ spectral regions will be helpful for testing this and other hypotheses.

Besides being embedded in H$_2$O ice, it is also possible that Europa’s CO$_2$ could
be stabilized by a non-H$_2$O component, which may cause the $\nu_{3,1}$ and $\nu_{3,2}$ features. A variety of materials—including phyllosilicates, organic ices, and salty ice—have been shown to trap CO$_2$, resulting in variably shifted $\nu_3$ band positions and even multiple $\nu_3$ minima in some cases (see for example Figure \ref{fig:lab_copmparisons} or refs: \cite{Hibbitts2007}; \cite{White2012}; \cite{Villanueva2023}). Of these, we find the possibility of salts to be a particularly intriguing option, as Europa’s chaos terrain appears to be enriched in salts (e.g., \cite{Fischer2015}; \cite{Ligier2016}; \cite{Fischer2017}), although sodium chloride remains the only firmly identified salt species on Europa (\cite{Trumbo2019}, \cite{Trumbo2022}). Nonetheless, more laboratory experiments on a wider variety of salts and conditions could prove useful to better assessing the possible role of salts hosting CO$_2$ on Europa.

\subsection{Comparison with Other Satellites}\label{sec:sat_comparisons}

Curiously, Europa's CO$_2$ is spectrally more similar to that seen on the Saturnian mid-sized satellites Hyperion and Iapetus than it is to that of its icy Galilean neighbors, Ganymede and Callisto (see Figure 7 from \citealp{Brown2025}). Neither Ganymede nor Callisto exhibit the complex double-peaked $\nu_3$ band seen on Europa, and the geographic distributions of their CO$_2$ seem to imply different origins as well. On Ganymede, the CO$_2\ \nu_3$ feature appears as a single asymmetric band centered around 4.26 $\mu$m at low latitudes, but shifts red-ward to resemble CO$_2$ in ASW at the poles \citep{Bockelee-Morvan2024}. On small spatial scales, Ganymede's CO$_2$ is most associated with dark material within older, heavily cratered terrain \citep{Hibbitts2003}, which does not suggest an endogenic origin. The CO$_2$ on Callisto exhibits a single $\nu_3$ band (near 4.25 $\micron$) and is strongest in a trailing-hemisphere ``bullseye" pattern suggestive of radiolytic origins \citep{Hibbitts2000, cartwright2024}, but Callisto's CO$_2$ is also associated with impact craters at higher spatial resolution in Galileo spectra \citep{Hibbitts2002}. While such CO$_2$-rich impact craters are consistent with the possibility of exposed native CO$_2$ in Callisto's crust, a robust spectral comparison between this potentially endogenic reservoir and the CO$_2$ seen on Europa is not possible due to the low spectral resolution of the Galileo data and inability of JWST to resolve such impact features. Future JWST NIRSpec observations spanning the CO$_2\ \nu_1+\nu_3$ combination band at Ganymede and Callisto would enable more robust comparisons, including confirmation that Ganymede's polar CO$_2$ exists in ASW (rather than the unknown phase dominant in Europa's icier regions).

In the Saturn system, Hyperion and the bright trailing hemisphere of Iapetus show remarkably similar CO$_2$ bands to Europa's chaos terrain, with each exhibiting a double-peaked $\nu_3$ band with minima near 4.25 $\micron$ and 4.27 $\micron$ and similarly narrow and nearly coincident $\nu_1+\nu_3$ combination bands \citep{Brown2025}. Such similarities may imply shared stabilizing mechanisms for the CO$_2$, but there is one potentially puzzling contradiction. While the Europa-like CO$_2$ signatures are seen only on the icier, trailing side of Iapetus (its dark leading hemisphere lacks a combination band altogether and exhibits a $\nu_3$ feature consistent with that of presumably organic-rich Phoebe), Europa's CO$_2$ follows its less-icy terrain. This difference in distribution relative to H$_2$O could mean that the spectral similarity between Europa and the two Saturnian satellites is merely coincidence, but we note that Europa's chaos terrains across the leading hemisphere are still much more spectrally icy than Iapetus' trailing side, which is contaminated by the implantation of dark dust from Phoebe \citep{Brown2025, Verbiscer2009phoebe,Hendrix2018book}. Therefore, we suggest that Hyperion, Iapetus' trailing hemisphere, and Europa could all share similar CO$_2$ trapping mechanisms. Future laboratory work studying the combination and fundamental bands of CO$_2$ hosted in relevant materials at the conditions of all three bodies would help address the possibility of whether a shared trapping mechanism for all three moons is feasible.

\section{Conclusion} \label{sec:conclusion}

Global JWST NIRSpec observations of Europa's CO$_2$ reveal that the strengths of the CO$_2$ absorption features are correlated to Europa's low-latitude large-scale chaos terrain on all but the trailing hemisphere, strongly suggesting that the CO$_2$ has an endogenic origin, in agreement with past interpretations based on leading-hemisphere data \citep{Trumbo2023,Villanueva2023,Cartwright2025,Kadoya2025}. The weaker CO$_2$ absorption on the trailing hemisphere may result from destruction by preferential charged particle bombardment, or from thermal or radiolytic reactions with contaminant species mixed in the ice.

The CO$_2\ \nu_1+\nu_3$ combination band maintains a constant band shape and position of 2.697 $\pm 0.0002\ \micron$ across the entire surface. Meanwhile, the CO$_2\ \nu_3$ feature appears as a doublet, with a shoulder at 4.240 $\mu$m and minima located at approximately 4.25 $\mu$m and 4.27 $\mu$m, though the exact positions shift systematically across the surface. We find that the band depth ratio between the two minima closely resembles Europa's water-ice distribution, with the longer-wavelength component becoming relatively more dominant in icier terrain. While this association is undoubtedly a clue to the stabilizing materials and mechanisms of the CO$_2$, Europa's signatures are not well-matched by H$_2$O-CO$_2$ mixtures studied to date.

We find that no existing laboratory data provide both a spectral match to Europa's CO$_2$ combination and asymmetric stretch bands and present a likely surface material, given current knowledge of Europa's surface composition. We suggest that future experiments exploring the effects of various salts on trapped CO$_2$ and investigating both the $\nu_1+\nu_3$ and $\nu_3$ regions may be a promising future direction.

\begin{acknowledgments}

This work is based on observations made with the NASA/ESA/CSA James Webb Space Telescope. The data analyzed in this work (accessible via \dataset[doi:10.17909/c8cj-qe67]{https://doi.org/10.17909/c8cj-qe67}) were obtained from the Mikulski Archive for Space Telescopes at the Space Telescope Science Institute, which is operated by the Association of Universities for Research in Astronomy, Inc., under NASA contract NAS 5-03127 for JWST. These observations are associated with program \#1250, \#4023, and \#9230. Support for programs \#4023 and \#9230 was provided by NASA through grants from the Space Telescope Science Institute, which is operated by the Association of Universities for Research in Astronomy, Inc., under NASA contract NAS 5-03127. Finally, we thank the reviewers for their insightful feedback, which helped us clarify details of the work.

\end{acknowledgments}

\facilities{JWST (NIRSpec)}

\software{astropy \citep{2013A&A...558A..33A,2018AJ....156..123A,2022ApJ...935..167A},
numpy \citep{harris2020array},
matplotlib \citep{Hunter:2007},
scipy \citep{2020SciPy-NMeth}}

\appendix 

\section{Choosing Bounds for the 3 Gaussian Model} \label{appendix:bounds}

\begin{figure}[h!]
    \figurenum{A1}
    \centering
    \includegraphics[width=0.97\linewidth]{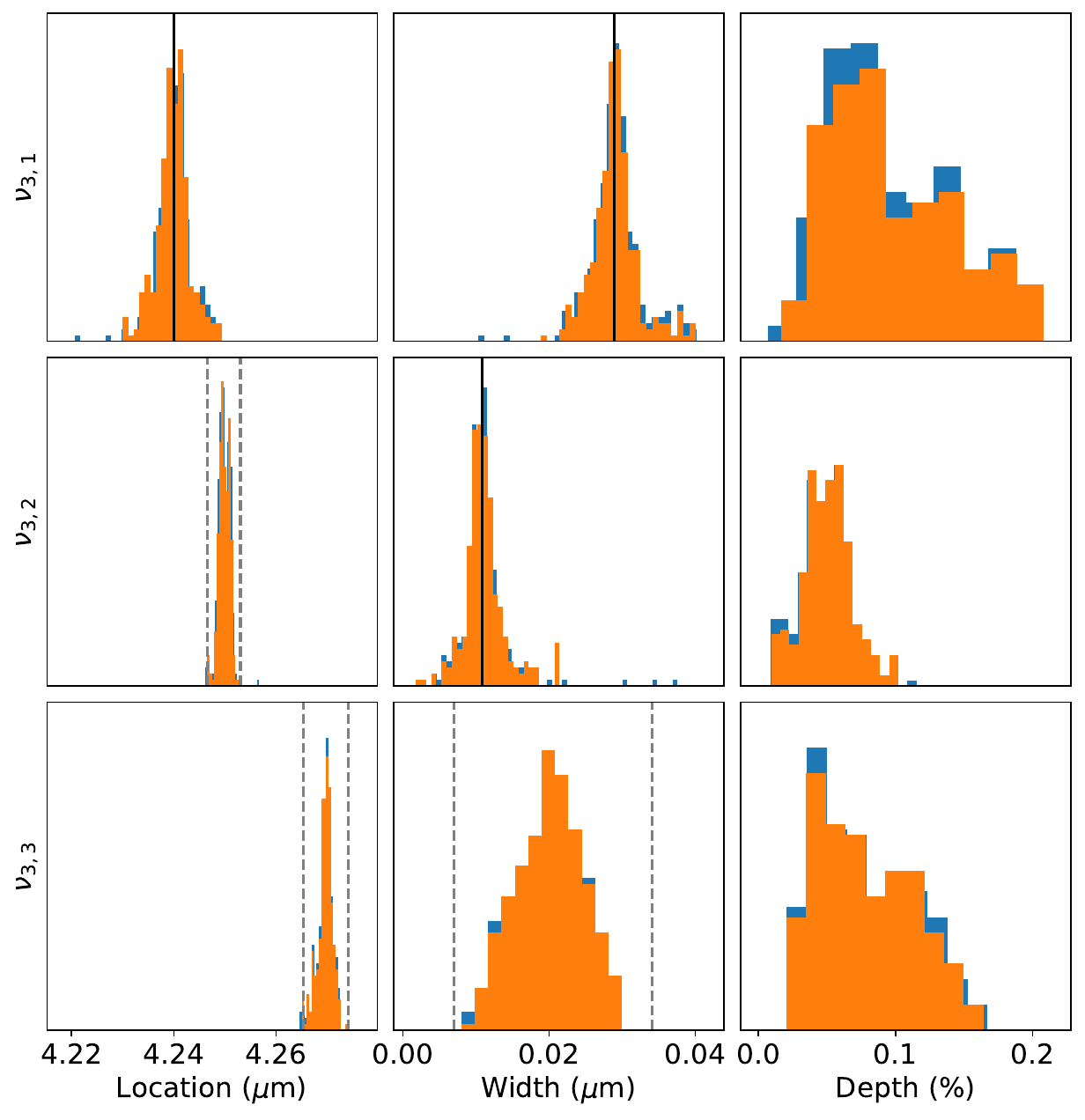}
    \caption{The blue histograms show the fitted Gaussian parameters for each spaxel in the data set when no fitting bounds were applied. The orange histograms show the fitted parameters after running the fitting algorithm with bounds lying 3-$\sigma$ from the median of the original fits. The black lines mark the locations where we fixed the widths of the CO$_2\ \nu_{3,1}$ and $\nu_{3,2}$ components and the location of the $\nu_{3,1}$ component and correspond to the median value with the outliers removed (orange histogram), while the gray dashed lines indicate the 3-$\sigma$ bounds (orange histograms) used for the non-fixed parameters. We used bounds of 0-0.3 for the depths of all three non-fixed components. These histograms informed the parameter bounds that we used for our three-Gaussian fitting model.}
    \label{fig:histograms}
\end{figure}

As discussed in Section \ref{sec: fitting}, the location and width (FWHM) of the CO$_2\ \nu_{3,1}$ component are highly degenerate with the $\nu_{3,2}$ component, making these parameters difficult to fully disentangle. Indeed, running the fitting algorithm without bounds results in large scatter in the location and width of the $\nu_{3,1}$ component and spatially incoherent maps, suggesting that it is not well-constrained by the model. Without evidence of coherent variation in the location and width of the $\nu_{3,1}$ component and because the distinct shoulder associated with the $\nu_{3,1}$ band is only visible in some pixels, we fix the location and width of the $\nu_{3,1}$ band at their median locations (4.240 $\micron$ and 0.029 $\micron$, respectively; see Figure \ref{fig:histograms}). Similarly, the width of the $\nu_{3,2}$ component is also highly degenerate without coherent evidence for variation, so we fix its value to the median of 0.011 $\micron$ obtained in our initial fits. As described in Section \ref{sec:methods}, fixing these parameters and introducing bounds for all other parameters based off of the histograms in Figure \ref{fig:histograms} produced better fits to the spectra and more spatially coherent maps of all parameters.

\section{Discussion of Degeneracies} \label{appendix:degeneracies}

\begin{figure}
    \figurenum{A2}
    \centering
    \includegraphics[width=0.95\linewidth]{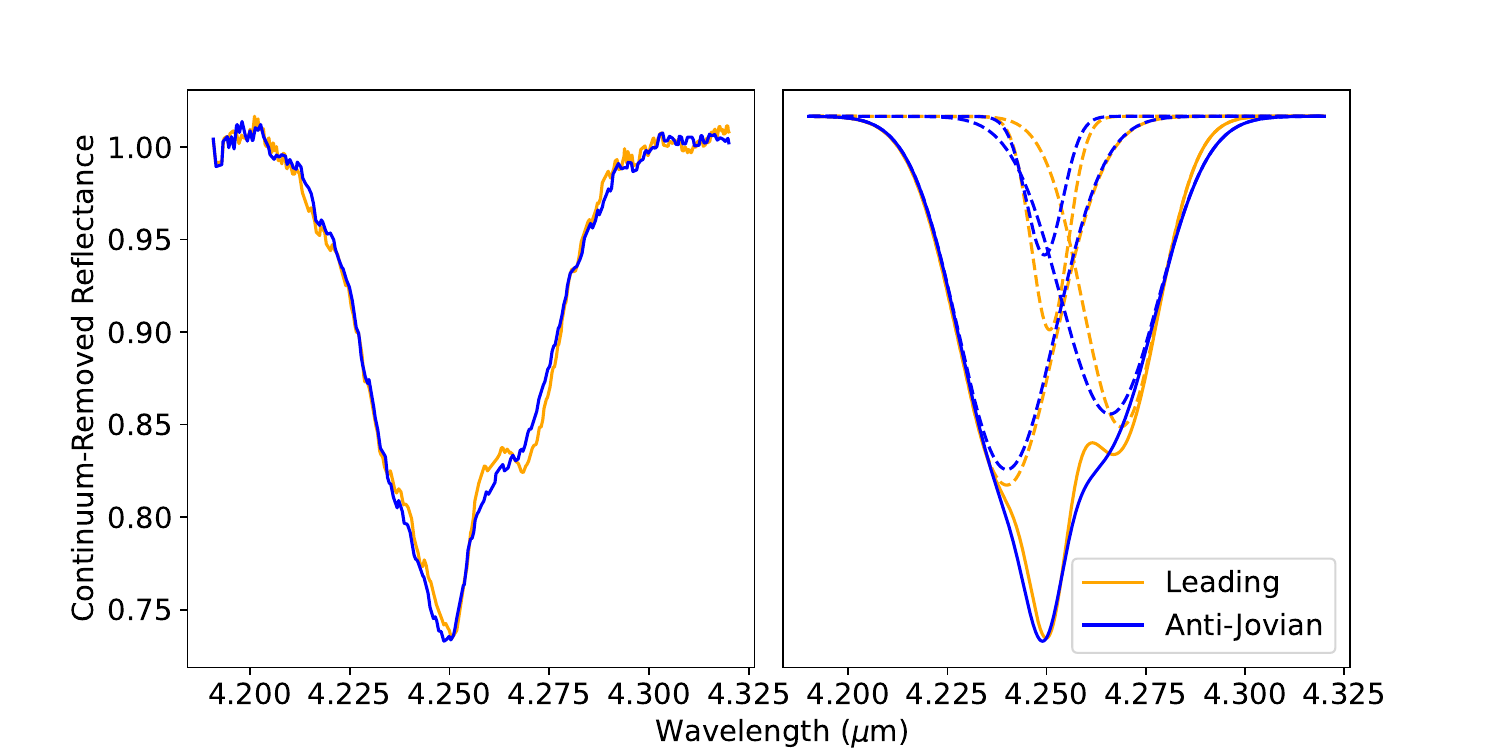}
    \caption{Two qualitatively similar spectra from within chaos terrain on Europa, one from the leading hemisphere and the other from the anti-Jovian hemisphere. Despite the similarities of the overall $\nu_3$ bands (left), the fitting algorithm returns a deeper $\nu_{3,2}$ component for the leading hemisphere spectrum and a broader $\nu_{3,3}$ component for the anti-Jovian spectrum. Given the degeneracies associated with overlapping features, the slight differences in the two spectra may or may not be correctly interpreted as resulting from these depth/width tradeoffs.}
    \label{fig:degeneracy}
\end{figure}

As mentioned in Section \ref{sec:methods}, Europa's CO$_2\ \nu_3$ feature is well-fit using three symmetric Gaussians. However, because there is significant overlap between the components of the $\nu_3$ band, there is unavoidably considerable degeneracy in the modeled fits. For example, Figure \ref{fig:degeneracy} shows two similar spectra from two different regions of chaos terrain that result in somewhat different modeled strengths of the three components. The fitting algorithm finds a deeper $\nu_{3,2}$ component (near 4.25 $\micron$) for the gold leading-hemisphere spectrum and a broader $\nu_{3,3}$ component (near 4.27 $\micron$) for the blue anti-Jovian spectrum. While the retrieved differences in components are driven by real observed differences in the spectra (the minima are more distinct from each other in the gold leading spectrum, for instance), degeneracies between the depths, widths, and locations of adjacent bands mean that we cannot say with full confidence that the spectral differences are correctly interpreted by the model. Nevertheless, coherent spatial patterns resulting from our modeling approach may still prove insightful for future laboratory experiments.

\section{Mapping the Components of the CO$_2\ \nu_3$ Feature} \label{appendix:map_components}

\begin{figure}
    \figurenum{A3}
    \centering
    \includegraphics[width=0.97\linewidth]{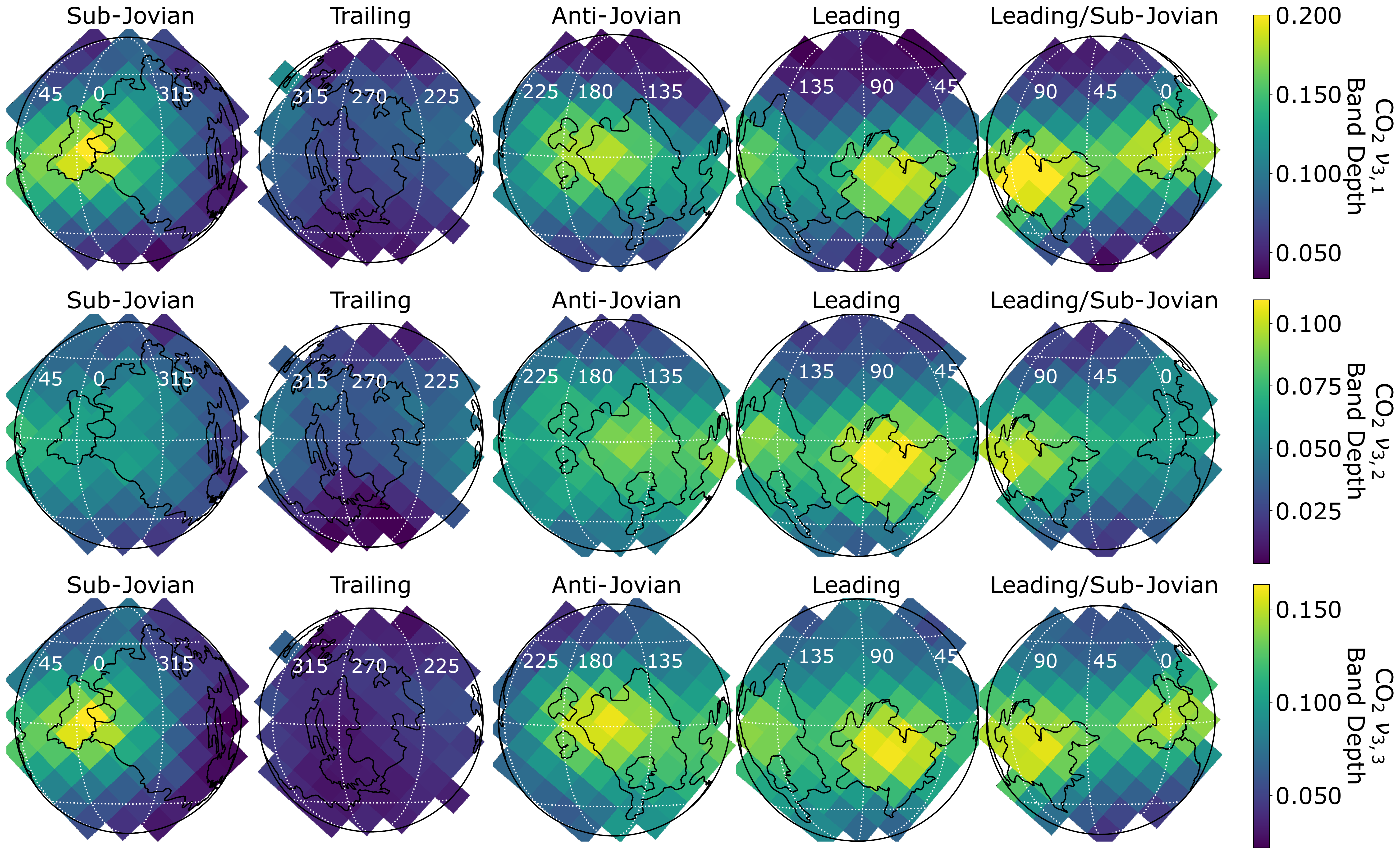}
    \caption{Depth maps of the three gaussian components of the CO$_2\ \nu_3$ feature as measured with our triple Gaussian fitting model. As in Figure \ref{fig:CO2_maps}, a uniform color scaling is used across all hemispheres for each Gaussian component. While the model that generated these maps is somewhat degenerate, it is notable that the $\nu_{3,1}$ Gaussian component is concentrated in the chaos terrain and equatorial regions, the $\nu_{3,2}$ component is strongest specifically within Tara Regio (centered near 75$\degree$W), and the $\nu_{3,3}$ component remains strong in icy terrain.}
    \label{fig:component_maps}
\end{figure}

\begin{figure*}[h!]
    \figurenum{A4}
    \centering
    \includegraphics[width=0.97\linewidth]{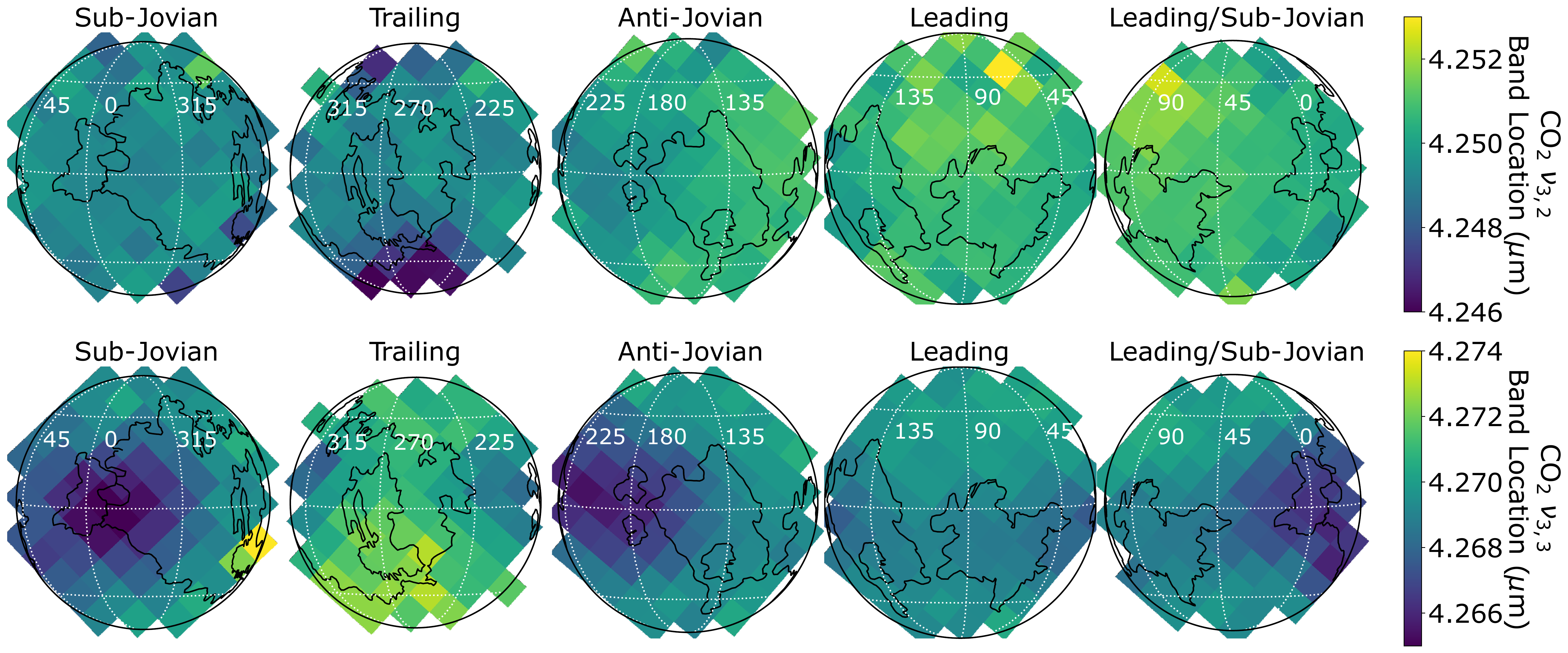}
    \caption{ Location of the CO$_2\ \nu_{3,2}$ and $\nu_{3,3}$ Gaussian components. We fixed the location of the $\nu_{3,1}$ minimum at 4.240 $\micron$ (based on Gaussian fits to the shoulder visible in some spaxels) and the widths of the $\nu_{3,1}$ and $\nu_{3,2}$ components at 0.029 and 0.011 $\micron$, respectively. \textbf{Top:} Location of the CO$_2\ \nu_{3,2}$ Gaussian component. While the location of the minimum does not shift much across the surface, it is significantly blue shifted on the trailing South pole. \textbf{Bottom:} Location of the CO$_2\ \nu_{3,3}$ minimum. The minimum strongly blue-shifts on the anti and sub-Jovian hemispheres, while moving red-ward in a pattern resembling the water ice map (Figure \ref{fig:water_map_comparison}) on the leading and trailing hemispheres.}
    \label{fig:feat_2_loc}
\end{figure*}

\begin{figure*}[h!]
    \figurenum{A5}
    \centering
    \includegraphics[width=0.97\linewidth]{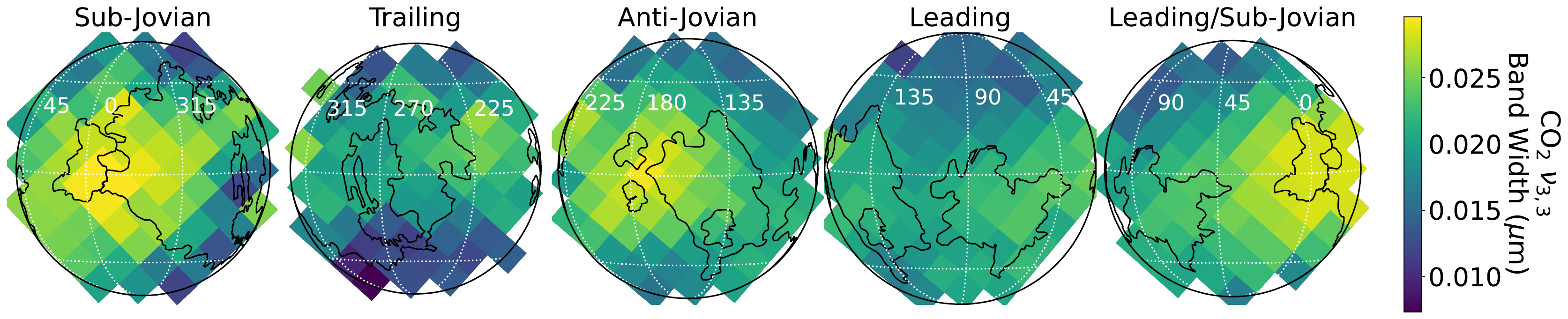}
    \caption{The full width at half maximum (FWHM) of the CO$_2\ \nu_{3,3}$ Gaussian component, which widens on the sub and anti-Jovian hemispheres and has a complementary distribution to the band location. This could explain why the $\nu_{3,2}$ and $\nu_{3,3}$ components appear to merge together on the sub and anti-Jovian hemispheres. To minimize free parameters, we fixed the widths of the CO$_2\ \nu_{3,1}$ and $\nu_{3,2}$ Gaussian components in our fitting model, as we lacked spectral evidence that they change width.}
    \label{fig:feat_2_width}
\end{figure*}

Assessment of the details of individual Gaussian components in our three-Gaussian model of the CO$_2\ \nu_3$ feature may provide more clues about the CO$_2$ trapping mechanism. Thus, we present distributions of each modeled component, despite noted degeneracies and the likely imperfection of such a model. Figure \ref{fig:component_maps} shows the depth maps for each Gaussian component of the feature. The $\nu_{3,1}$ Gaussian component appears to be the most concentrated to the equator and chaos terrain. This may be a sign that the mechanism responsible for the shoulder at 4.240 $\micron$ in Europa's CO$_2\ \nu_3$ feature is more dependent on non-ice materials or sensitive to temperature than the mechanism behind the other two components.

The map for the $\nu_{3,2}$ Gaussian component (near 4.25 $\micron$), on the other hand, particularly highlights Tara Regio on the leading hemisphere. It is possible that something compositionally unique about Tara Regio, such as its particular enhancement in irradiated NaCl \citep{Trumbo2019}, may be resulting in such a particular association with this component. However, it is important to note the degeneracies associated with the overlapping components of the $\nu_3$ band, as discussed in Appendix \ref{appendix:degeneracies}. In our model, the $\nu_{3,3}$ Gaussian component of the CO$_2\ \nu_3$ feature closely follows the $\nu_{3,1}$ component, but is less concentrated to the chaos terrain and equatorial latitudes. This component also becomes noticeably weaker than the other components on the less-icy, more-irradiated trailing hemisphere. This distribution is in agreement with the observation that the $\nu_{3,3}$ minimum of the CO$_2\ \nu_3$ feature fares better in icy terrain compared to the short-wavelength components.

The location of the $\nu_{3,3}$ Gaussian component of the CO$_2\ \nu_3$ feature (near 4.27 $\micron$) strongly blue-shifts on the anti and sub-Jovian hemispheres, as seen in Figures \ref{fig:com_spectra} and \ref{fig:feat_2_loc}. Meanwhile, the feature appears to red-shift in more icy terrain, resembling the proxy H$_2$O ice map in Figure \ref{fig:water_map_comparison} on only the leading and trailing hemispheres. While it is unclear what causes the blue-shifting at the sub- and anti-Jovian points, we note that these are regions of sharp compositional transition between the icier leading hemisphere and the less-icy, more heavily bombarded trailing hemisphere.

The fitted position of the CO$_2\ \nu_{3,2}$ feature remains far more consistent, with the exception of a dramatic blue-shift on the trailing south pole. This can also be observed in the spectrum itself shown in Figure \ref{fig:com_spectra}, and could have to do with the increased water-ice content of the trailing south pole, as shown in Figure \ref{fig:water_map_comparison}. However, other icy regions such as the leading north pole do not exhibit this blue shift.

We also report the fitted width of the CO$_2\ \nu_{3,3}$ component in Figure \ref{fig:feat_2_width} (without evidence of width variations, the widths of the $\nu_{3,1}$ and $\nu_{3,2}$ components were fixed to minimize free parameters). This Gaussian component of the $\nu_3$ feature broadens on the sub and anti-Jovian hemispheres, roughly mirroring the blue-shifted locations we find in Figure \ref{fig:feat_2_loc}. This is reflected in the spectra in Figure \ref{fig:com_spectra}, where the $\nu_{3,3}$ Gaussian component appears to merge into the $\nu_{3,2}$ component, obscuring the minimum near 4.27 $\micron$ on the sub and anti-Jovian hemispheres.

\section{Comparing the Asymmetric Stretch and Combination Bands} \label{appendix:D}

\begin{figure}[h!]
    \figurenum{A6}
    \centering
    \includegraphics[width=0.97\linewidth]{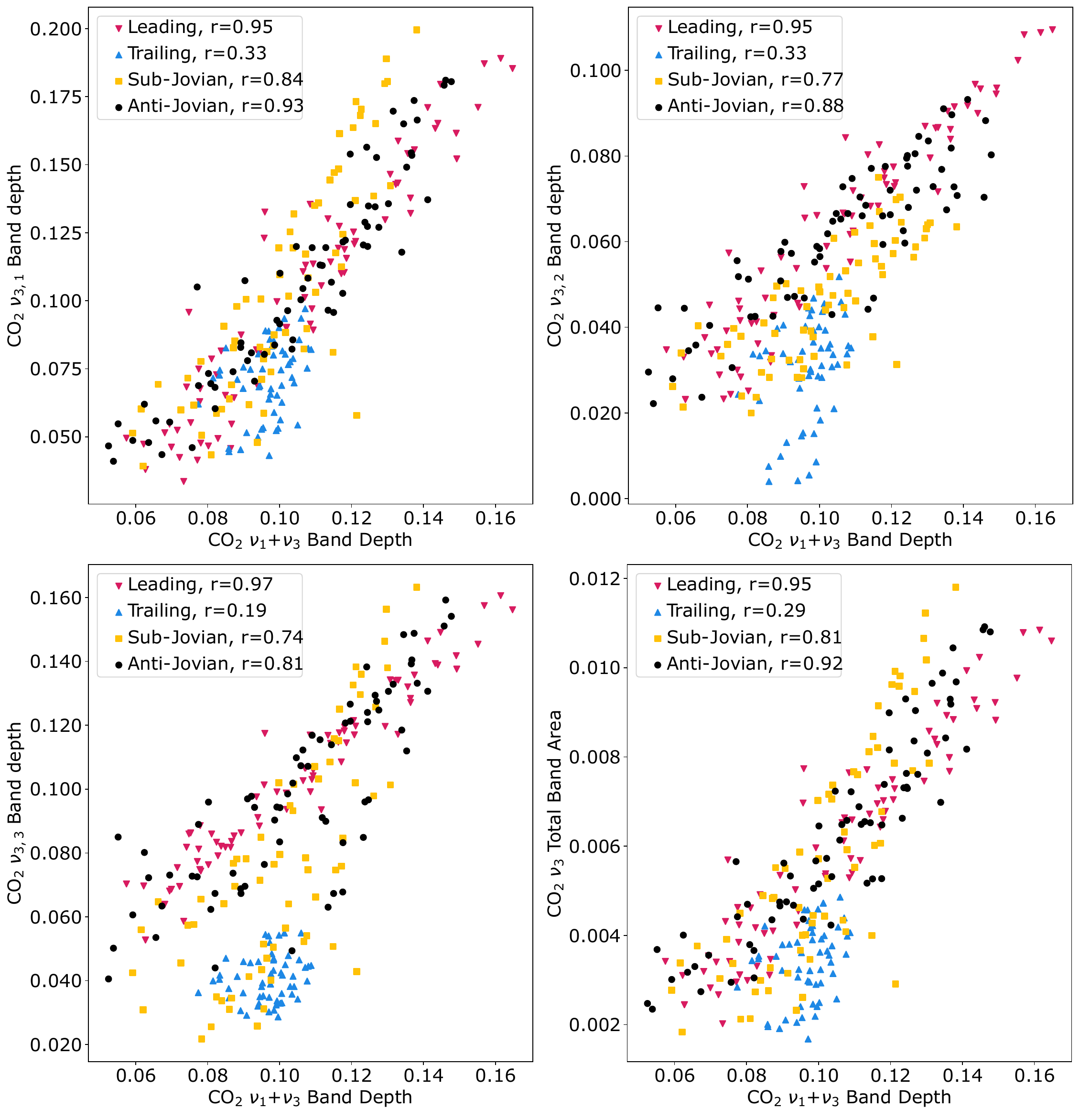}
    \caption{Plots of the different CO$_2\ \nu_3$ component band depths and total band area as a function of the CO$_2\ \nu_1+\nu_3$ depth, with the Pearson correlation coefficients labeled. The components of the $\nu_3$ feature correlate well with the combination band on all hemispheres except the trailing, which does not have a significant correlation coefficient.}
    \label{fig:correlations}
\end{figure}

To understand how the CO$_2\ \nu_3$ and CO$_2\ \nu_1+\nu_3$ bands are related to each other, we measure correlations between the two, including correlations between the combination band and individual $\nu_3$ components (Figure \ref{fig:correlations}). We find that the total CO$_2\ \nu_3$ band area and CO$_2\ \nu_1+\nu_3$ band depths correlate well (Pearson Correlation coefficient r$\geq0.84$) on the leading, sub-Jovian, and anti-Jovian hemispheres. This implies that despite the variations discussed above, the two CO$_2$ bands exhibit a similar surface distribution concentrated on chaos terrain. However, the similarity between the correlations of the combination band with each $\nu_3$ component on the same hemispheres suggest that all bands are following the overall abundance of CO$_2$ and precludes distinguishing which CO$_2\ \nu_3$ band the combination band is most associated with. The lack of a robust correlation between the CO$_2\ \nu_3$ band area and CO$_2\ \nu_1+\nu_3$ bands on the trailing hemisphere (r$\leq0.33$) is puzzling and could partially reflect difficulties in measuring the very weak combination bands on the trailing side. However, this lack of correlation could also be a clue to the physical state of the CO$_2$, implying different behavior of the $\nu_1$ and $\nu_3$ modes across trapping mechanisms or, potentially, a $\nu_3$ component that is not successfully retrieved by our modeling.

\section{Removing Systematics from the $^{13}$CO$_2$ Region} \label{appendix:E}

\begin{figure}[h!]
    \figurenum{A7}
    \centering
    \includegraphics[width=1\linewidth]{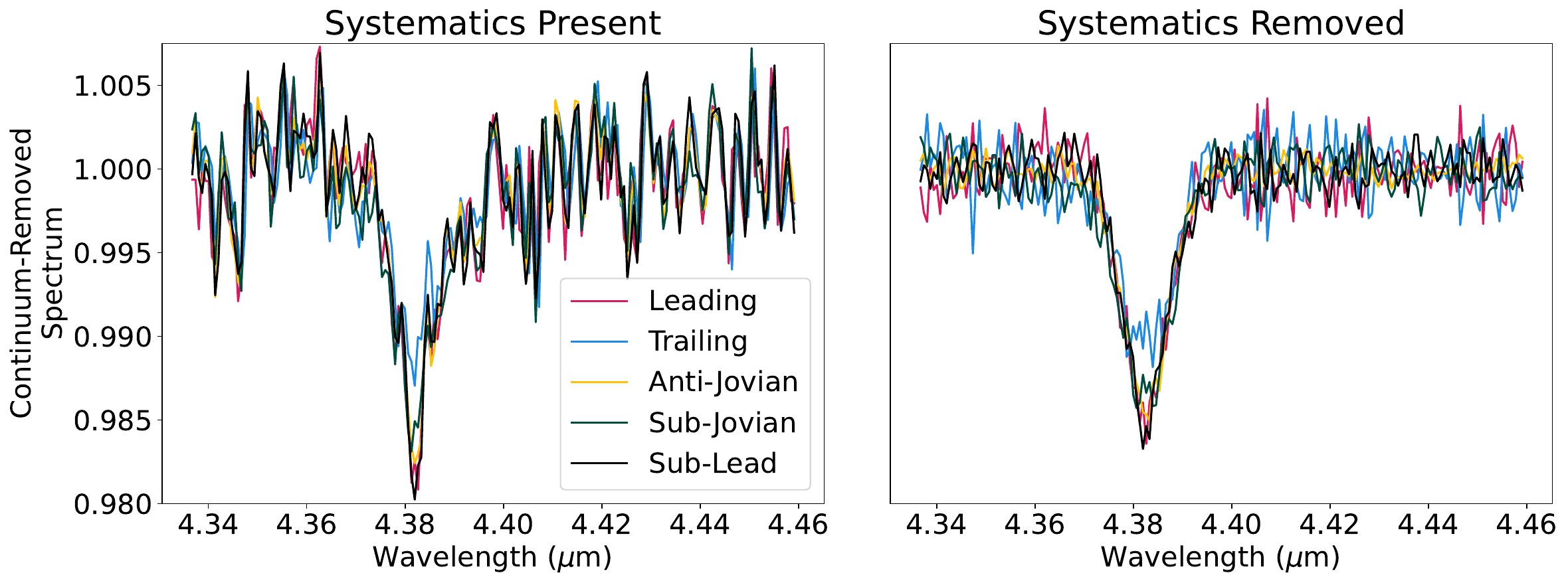}
    \caption{\textbf{Left:} The original full hemisphere averaged $^{13}$CO$_2$ spectra with the systematic signal present. \textbf{Right:} The same spectra, but with the signal removed. This removal allowed us to determine the $^{13}$CO$_2$/$^{12}$CO$_2$ band area ratios with lower uncertainties.}
    \label{fig:13CO2_systematics}
\end{figure}

Figure \ref{fig:13CO2_systematics} illustrates the systematics present near the $^{13}$CO$_2$ band mentioned in Section \ref{sec:13C}. These systematics could result from instrument systematics, residual solar features that were not entirely removed, or a combination of both.  The systematic signal appeared identical in observations of all hemispheres, allowing us to remove it as detailed in Section \ref{sec:13C}. We note that the measured $^{13}$CO$_2$/$^{12}$CO$_2$ band area ratios were similar regardless of if the systematics were removed or not, but removing them substantially improved the precision of our measurements.

\section{CO$_2$ Band Measurements for Individual Chaos Regions}\label{appendix:F}

We also report measurements of the CO$_2$ band strengths for individual chaos regions (Table \ref{tab:chaos_abs}). We analyze the leading, trailing, sub- and anti-Jovian geometries for each band (excluding the leading/sub-Jovian geometry for the asymmetric stretch band so as to be consistent with the combination band observations). We consider a spaxel to be within a chaos region if $>50\%$ of its area lies within chaos terrain defined by the maps of \cite{Leonard2024}.

\begin{deluxetable*}{ccccc|cc}
\tablenum{A1}
\startdata
\\
    &&\textbf{Terrain}& \textbf{Median} $\bm{\nu_3}$& & \textbf{Median} $\bm{\nu_1+\nu_3}$ &\\
    &\textbf{Region}&\textbf{Type}&\textbf{Band Area} \textbf{($\bm{\mu}$m)} & \textbf{Spaxels}& \textbf{Band Depth} \textbf{($\bm{\%}$)} &\textbf{Spaxels}\\ \hline
    &Non-Chaos&-&0.004 $\pm$ 0.002& 190 & 9.4 $\pm$ 1.9 & 191\\
    &Tara&Mottled&0.009 $\pm$ 0.001& 13 & 14.4 $\pm$ 1.2 & 16\\
    &Powys&Mottled&0.008 $\pm$ 0.001& 24 & 12.8 $\pm$ 1.3 & 24\\
    &West Annwn&Dark&0.011 $\pm$ 0.001 & 3 & 13.0 $\pm$ 0.6 & 3\\
    &East Annwn&Dark&0.004 $\pm$ 0.002& 36 & 10.4 $\pm$ 1.1 & 34\\
    &Dyfed&Dark&0.004 $\pm$ 0.001& 9 & 9.9 $\pm$ 0.5 & 9\\
\enddata
\caption{Median band area and depth of the CO$_2\ \nu_3$ and CO$_2\ \nu_1+\nu_3$ bands, respectively, in each chaos region. Error bars are the standard deviation of the measurements. The Tara, Powys, and Western Annwn regions on the leading, anti-, and sub-Jovian hemispheres have the greatest CO$_2$ absorption, whereas Eastern Annwn and Dyfed on the sub-Jovian and trailing hemispheres have weaker CO$_2$ absorption. The weaker absorption of Dyfed and Eastern Annwn Regio is representative of the lack of a CO$_2$-chaos terrain association on the trailing hemisphere (seen in Figure \ref{fig:CO2_maps}).}
\label{tab:chaos_abs}
\end{deluxetable*}

\bibliography{sample701}{}

@ARTICLE{2022ApJ...935..167A,
       author = {{Astropy Collaboration} and {Price-Whelan}, Adrian M. and {Lim}, Pey Lian and {Earl}, Nicholas and {Starkman}, Nathaniel and {Bradley}, Larry and {Shupe}, David L. and {Patil}, Aarya A. and {Corrales}, Lia and {Brasseur}, C.~E. and {N{\"o}the}, Maximilian and {Donath}, Axel and {Tollerud}, Erik and {Morris}, Brett M. and {Ginsburg}, Adam and {Vaher}, Eero and {Weaver}, Benjamin A. and {Tocknell}, James and {Jamieson}, William and {van Kerkwijk}, Marten H. and {Robitaille}, Thomas P. and {Merry}, Bruce and {Bachetti}, Matteo and {G{\"u}nther}, H. Moritz and {Aldcroft}, Thomas L. and {Alvarado-Montes}, Jaime A. and {Archibald}, Anne M. and {B{\'o}di}, Attila and {Bapat}, Shreyas and {Barentsen}, Geert and {Baz{\'a}n}, Juanjo and {Biswas}, Manish and {Boquien}, M{\'e}d{\'e}ric and {Burke}, D.~J. and {Cara}, Daria and {Cara}, Mihai and {Conroy}, Kyle E. and {Conseil}, Simon and {Craig}, Matthew W. and {Cross}, Robert M. and {Cruz}, Kelle L. and {D'Eugenio}, Francesco and {Dencheva}, Nadia and {Devillepoix}, Hadrien A.~R. and {Dietrich}, J{\"o}rg P. and {Eigenbrot}, Arthur Davis and {Erben}, Thomas and {Ferreira}, Leonardo and {Foreman-Mackey}, Daniel and {Fox}, Ryan and {Freij}, Nabil and {Garg}, Suyog and {Geda}, Robel and {Glattly}, Lauren and {Gondhalekar}, Yash and {Gordon}, Karl D. and {Grant}, David and {Greenfield}, Perry and {Groener}, Austen M. and {Guest}, Steve and {Gurovich}, Sebastian and {Handberg}, Rasmus and {Hart}, Akeem and {Hatfield-Dodds}, Zac and {Homeier}, Derek and {Hosseinzadeh}, Griffin and {Jenness}, Tim and {Jones}, Craig K. and {Joseph}, Prajwel and {Kalmbach}, J. Bryce and {Karamehmetoglu}, Emir and {Ka{\l}uszy{\'n}ski}, Miko{\l}aj and {Kelley}, Michael S.~P. and {Kern}, Nicholas and {Kerzendorf}, Wolfgang E. and {Koch}, Eric W. and {Kulumani}, Shankar and {Lee}, Antony and {Ly}, Chun and {Ma}, Zhiyuan and {MacBride}, Conor and {Maljaars}, Jakob M. and {Muna}, Demitri and {Murphy}, N.~A. and {Norman}, Henrik and {O'Steen}, Richard and {Oman}, Kyle A. and {Pacifici}, Camilla and {Pascual}, Sergio and {Pascual-Granado}, J. and {Patil}, Rohit R. and {Perren}, Gabriel I. and {Pickering}, Timothy E. and {Rastogi}, Tanuj and {Roulston}, Benjamin R. and {Ryan}, Daniel F. and {Rykoff}, Eli S. and {Sabater}, Jose and {Sakurikar}, Parikshit and {Salgado}, Jes{\'u}s and {Sanghi}, Aniket and {Saunders}, Nicholas and {Savchenko}, Volodymyr and {Schwardt}, Ludwig and {Seifert-Eckert}, Michael and {Shih}, Albert Y. and {Jain}, Anany Shrey and {Shukla}, Gyanendra and {Sick}, Jonathan and {Simpson}, Chris and {Singanamalla}, Sudheesh and {Singer}, Leo P. and {Singhal}, Jaladh and {Sinha}, Manodeep and {Sip{\H{o}}cz}, Brigitta M. and {Spitler}, Lee R. and {Stansby}, David and {Streicher}, Ole and {{\v{S}}umak}, Jani and {Swinbank}, John D. and {Taranu}, Dan S. and {Tewary}, Nikita and {Tremblay}, Grant R. and {de Val-Borro}, Miguel and {Van Kooten}, Samuel J. and {Vasovi{\'c}}, Zlatan and {Verma}, Shresth and {de Miranda Cardoso}, Jos{\'e} Vin{\'\i}cius and {Williams}, Peter K.~G. and {Wilson}, Tom J. and {Winkel}, Benjamin and {Wood-Vasey}, W.~M. and {Xue}, Rui and {Yoachim}, Peter and {Zhang}, Chen and {Zonca}, Andrea and {Astropy Project Contributors}},
        title = "{The Astropy Project: Sustaining and Growing a Community-oriented Open-source Project and the Latest Major Release (v5.0) of the Core Package}",
      journal = {\apj},
         year = 2022,
        month = aug,
       volume = {935},
       number = {2},
          eid = {167},
        pages = {167},
          doi = {10.3847/1538-4357/ac7c74},
archivePrefix = {arXiv},
       eprint = {2206.14220},
 primaryClass = {astro-ph.IM},
       adsurl = {https://ui.adsabs.harvard.edu/abs/2022ApJ...935..167A}
}

@ARTICLE{Nordheim2022,
       author = {{Nordheim}, T.~A. and {Regoli}, L.~H. and {Harris}, C.~D.~K. and {Paranicas}, C. and {Hand}, K.~P. and {Jia}, X.},
        title = "{Magnetospheric Ion Bombardment of Europa's Surface}",
      journal = {\psj},
         year = 2022,
        month = jan,
       volume = {3},
       number = {1},
          eid = {5},
        pages = {5},
          doi = {10.3847/PSJ/ac382a},
       adsurl = {https://ui.adsabs.harvard.edu/abs/2022PSJ.....3....5N}
}

@ARTICLE{2018AJ....156..123A,
       author = {{Astropy Collaboration} and {Price-Whelan}, A.~M. and {Sip{\H{o}}cz}, B.~M. and {G{\"u}nther}, H.~M. and {Lim}, P.~L. and {Crawford}, S.~M. and {Conseil}, S. and {Shupe}, D.~L. and {Craig}, M.~W. and {Dencheva}, N. and {Ginsburg}, A. and {VanderPlas}, J.~T. and {Bradley}, L.~D. and {P{\'e}rez-Su{\'a}rez}, D. and {de Val-Borro}, M. and {Aldcroft}, T.~L. and {Cruz}, K.~L. and {Robitaille}, T.~P. and {Tollerud}, E.~J. and {Ardelean}, C. and {Babej}, T. and {Bach}, Y.~P. and {Bachetti}, M. and {Bakanov}, A.~V. and {Bamford}, S.~P. and {Barentsen}, G. and {Barmby}, P. and {Baumbach}, A. and {Berry}, K.~L. and {Biscani}, F. and {Boquien}, M. and {Bostroem}, K.~A. and {Bouma}, L.~G. and {Brammer}, G.~B. and {Bray}, E.~M. and {Breytenbach}, H. and {Buddelmeijer}, H. and {Burke}, D.~J. and {Calderone}, G. and {Cano Rodr{\'\i}guez}, J.~L. and {Cara}, M. and {Cardoso}, J.~V.~M. and {Cheedella}, S. and {Copin}, Y. and {Corrales}, L. and {Crichton}, D. and {D'Avella}, D. and {Deil}, C. and {Depagne}, {\'E}. and {Dietrich}, J.~P. and {Donath}, A. and {Droettboom}, M. and {Earl}, N. and {Erben}, T. and {Fabbro}, S. and {Ferreira}, L.~A. and {Finethy}, T. and {Fox}, R.~T. and {Garrison}, L.~H. and {Gibbons}, S.~L.~J. and {Goldstein}, D.~A. and {Gommers}, R. and {Greco}, J.~P. and {Greenfield}, P. and {Groener}, A.~M. and {Grollier}, F. and {Hagen}, A. and {Hirst}, P. and {Homeier}, D. and {Horton}, A.~J. and {Hosseinzadeh}, G. and {Hu}, L. and {Hunkeler}, J.~S. and {Ivezi{\'c}}, {\v{Z}}. and {Jain}, A. and {Jenness}, T. and {Kanarek}, G. and {Kendrew}, S. and {Kern}, N.~S. and {Kerzendorf}, W.~E. and {Khvalko}, A. and {King}, J. and {Kirkby}, D. and {Kulkarni}, A.~M. and {Kumar}, A. and {Lee}, A. and {Lenz}, D. and {Littlefair}, S.~P. and {Ma}, Z. and {Macleod}, D.~M. and {Mastropietro}, M. and {McCully}, C. and {Montagnac}, S. and {Morris}, B.~M. and {Mueller}, M. and {Mumford}, S.~J. and {Muna}, D. and {Murphy}, N.~A. and {Nelson}, S. and {Nguyen}, G.~H. and {Ninan}, J.~P. and {N{\"o}the}, M. and {Ogaz}, S. and {Oh}, S. and {Parejko}, J.~K. and {Parley}, N. and {Pascual}, S. and {Patil}, R. and {Patil}, A.~A. and {Plunkett}, A.~L. and {Prochaska}, J.~X. and {Rastogi}, T. and {Reddy Janga}, V. and {Sabater}, J. and {Sakurikar}, P. and {Seifert}, M. and {Sherbert}, L.~E. and {Sherwood-Taylor}, H. and {Shih}, A.~Y. and {Sick}, J. and {Silbiger}, M.~T. and {Singanamalla}, S. and {Singer}, L.~P. and {Sladen}, P.~H. and {Sooley}, K.~A. and {Sornarajah}, S. and {Streicher}, O. and {Teuben}, P. and {Thomas}, S.~W. and {Tremblay}, G.~R. and {Turner}, J.~E.~H. and {Terr{\'o}n}, V. and {van Kerkwijk}, M.~H. and {de la Vega}, A. and {Watkins}, L.~L. and {Weaver}, B.~A. and {Whitmore}, J.~B. and {Woillez}, J. and {Zabalza}, V. and {Astropy Contributors}},
        title = "{The Astropy Project: Building an Open-science Project and Status of the v2.0 Core Package}",
      journal = {\aj},
         year = 2018,
        month = sep,
       volume = {156},
       number = {3},
          eid = {123},
        pages = {123},
          doi = {10.3847/1538-3881/aabc4f},
archivePrefix = {arXiv},
       eprint = {1801.02634},
 primaryClass = {astro-ph.IM},
       adsurl = {https://ui.adsabs.harvard.edu/abs/2018AJ....156..123A}
}

@ARTICLE{2013A&A...558A..33A,
       author = {{Astropy Collaboration} and {Robitaille}, Thomas P. and
         {Tollerud}, Erik J. and {Greenfield}, Perry and {Droettboom}, Michael and
         {Bray}, Erik and {Aldcroft}, Tom and {Davis}, Matt and
         {Ginsburg}, Adam and {Price-Whelan}, Adrian M. and
         {Kerzendorf}, Wolfgang E. and {Conley}, Alexander and {Crighton}, Neil and
         {Barbary}, Kyle and {Muna}, Demitri and {Ferguson}, Henry and
         {Grollier}, Fr{\'e}d{\'e}ric and {Parikh}, Madhura M. and
         {Nair}, Prasanth H. and {Unther}, Hans M. and {Deil}, Christoph and
         {Woillez}, Julien and {Conseil}, Simon and {Kramer}, Roban and
         {Turner}, James E.~H. and {Singer}, Leo and {Fox}, Ryan and
         {Weaver}, Benjamin A. and {Zabalza}, Victor and {Edwards}, Zachary I. and
         {Azalee Bostroem}, K. and {Burke}, D.~J. and {Casey}, Andrew R. and
         {Crawford}, Steven M. and {Dencheva}, Nadia and {Ely}, Justin and
         {Jenness}, Tim and {Labrie}, Kathleen and {Lim}, Pey Lian and
         {Pierfederici}, Francesco and {Pontzen}, Andrew and {Ptak}, Andy and
         {Refsdal}, Brian and {Servillat}, Mathieu and {Streicher}, Ole},
        title = "{Astropy: A community Python package for astronomy}",
      journal = {\aap},
         year = "2013",
        month = "Oct",
       volume = {558},
          eid = {A33},
        pages = {A33},
          doi = {10.1051/0004-6361/201322068},
archivePrefix = {arXiv},
       eprint = {1307.6212},
 primaryClass = {astro-ph.IM},
       adsurl = {https://ui.adsabs.harvard.edu/abs/2013A&A...558A..33A}
}

@ARTICLE{Trumbo2022,
       author = {{Trumbo}, Samantha K. and {Becker}, Tracy M. and {Brown}, Michael E. and {Denman}, William T.~P. and {Molyneux}, Philippa and {Hendrix}, Amanda and {Retherford}, Kurt D. and {Roth}, Lorenz and {Alday}, Juan},
        title = "{A New UV Spectral Feature on Europa: Confirmation of NaCl in Leading-hemisphere Chaos Terrain}",
      journal = {\psj},
         year = 2022,
        month = feb,
       volume = {3},
       number = {2},
          eid = {27},
        pages = {27},
          doi = {10.3847/PSJ/ac4580},
archivePrefix = {arXiv},
       eprint = {2201.01333},
 primaryClass = {astro-ph.EP},
       adsurl = {https://ui.adsabs.harvard.edu/abs/2022PSJ.....3...27T}
}

@ARTICLE{Carrozzo2018Ceres,
       author = {{Carrozzo}, Filippo Giacomo and {De Sanctis}, Maria Cristina and {Raponi}, Andrea and {Ammannito}, Eleonora and {Castillo-Rogez}, Julie and {Ehlmann}, Bethany L. and {Marchi}, Simone and {Stein}, Nathaniel and {Ciarniello}, Mauro and {Tosi}, Federico and {Capaccioni}, Fabrizio and {Capria}, Maria Teresa and {Fonte}, Sergio and {Formisano}, Michelangelo and {Frigeri}, Alessandro and {Giardino}, Marco and {Longobardo}, Andrea and {Magni}, Gianfranco and {Palomba}, Ernesto and {Zambon}, Francesca and {Raymond}, Carol A. and {Russell}, Christopher T.},
        title = "{Nature, formation, and distribution of carbonates on Ceres}",
      journal = {Science Advances},
         year = 2018,
        month = mar,
       volume = {4},
       number = {3},
        pages = {e1701645},
          doi = {10.1126/sciadv.1701645},
       adsurl = {https://ui.adsabs.harvard.edu/abs/2018SciA....4.1645C}
}

@ARTICLE{deSanctis2016Ceres,
       author = {{de Sanctis}, M.~C. and {Raponi}, A. and {Ammannito}, E. and {Ciarniello}, M. and {Toplis}, M.~J. and {McSween}, H.~Y. and {Castillo-Rogez}, J.~C. and {Ehlmann}, B.~L. and {Carrozzo}, F.~G. and {Marchi}, S. and {Tosi}, F. and {Zambon}, F. and {Capaccioni}, F. and {Capria}, M.~T. and {Fonte}, S. and {Formisano}, M. and {Frigeri}, A. and {Giardino}, M. and {Longobardo}, A. and {Magni}, G. and {Palomba}, E. and {McFadden}, L.~A. and {Pieters}, C.~M. and {Jaumann}, R. and {Schenk}, P. and {Mugnuolo}, R. and {Raymond}, C.~A. and {Russell}, C.~T.},
        title = "{Bright carbonate deposits as evidence of aqueous alteration on (1) Ceres}",
      journal = {\nat},
         year = 2016,
        month = aug,
       volume = {536},
       number = {7614},
        pages = {54-57},
          doi = {10.1038/nature18290},
       adsurl = {https://ui.adsabs.harvard.edu/abs/2016Natur.536...54D}
}

@ARTICLE{HansenMcCord2004,
       author = {{Hansen}, Gary B. and {McCord}, Thomas B.},
        title = "{Amorphous and crystalline ice on the Galilean satellites: A balance between thermal and radiolytic processes}",
      journal = {Journal of Geophysical Research (Planets)},
         year = 2004,
        month = jan,
       volume = {109},
       number = {E1},
          eid = {E01012},
        pages = {E01012},
          doi = {10.1029/2003JE002149},
       adsurl = {https://ui.adsabs.harvard.edu/abs/2004JGRE..109.1012H}
}

@inbook{Paranicas2009,
       author = {{Paranicas}, C. and {Cooper}, J.~F. and {Garrett}, H.~B. and {Johnson}, R.~E. and {Sturner}, S.~J.},
        chapter = "{Europa's Radiation Environment and Its Effects on the Surface}",
    booktitle = {Europa},
         year = 2009,
       editor = {{Pappalardo}, Robert T. and {McKinnon}, William B. and {Khurana}, Krishan K.},
        pages = {529},
       adsurl = {https://ui.adsabs.harvard.edu/abs/2009euro.book..529P}
}

@Article{        harris2020array,
 title         = {Array programming with {NumPy}},
 author        = {Charles R. Harris and K. Jarrod Millman and St{\'{e}}fan J.
                 van der Walt and Ralf Gommers and Pauli Virtanen and David
                 Cournapeau and Eric Wieser and Julian Taylor and Sebastian
                 Berg and Nathaniel J. Smith and Robert Kern and Matti Picus
                 and Stephan Hoyer and Marten H. van Kerkwijk and Matthew
                 Brett and Allan Haldane and Jaime Fern{\'{a}}ndez del
                 R{\'{i}}o and Mark Wiebe and Pearu Peterson and Pierre
                 G{\'{e}}rard-Marchant and Kevin Sheppard and Tyler Reddy and
                 Warren Weckesser and Hameer Abbasi and Christoph Gohlke and
                 Travis E. Oliphant},
 year          = {2020},
 month         = sep,
 journal       = {Nature},
 volume        = {585},
 number        = {7825},
 pages         = {357--362},
 doi           = {10.1038/s41586-020-2649-2},
 publisher     = {Springer Science and Business Media {LLC}},
 url           = {https://doi.org/10.1038/s41586-020-2649-2}
}

@Article{Hunter:2007,
  Author    = {Hunter, J. D.},
  Title     = {Matplotlib: A 2D graphics environment},
  Journal   = {Computing in Science \& Engineering},
  Volume    = {9},
  Number    = {3},
  Pages     = {90--95},
  publisher = {IEEE COMPUTER SOC},
  doi       = {10.1109/MCSE.2007.55},
  year      = 2007
}

@ARTICLE{2020SciPy-NMeth,
  author  = {Virtanen, Pauli and Gommers, Ralf and Oliphant, Travis E. and
            Haberland, Matt and Reddy, Tyler and Cournapeau, David and
            Burovski, Evgeni and Peterson, Pearu and Weckesser, Warren and
            Bright, Jonathan and {van der Walt}, St{\'e}fan J. and
            Brett, Matthew and Wilson, Joshua and Millman, K. Jarrod and
            Mayorov, Nikolay and Nelson, Andrew R. J. and Jones, Eric and
            Kern, Robert and Larson, Eric and Carey, C J and
            Polat, {\.I}lhan and Feng, Yu and Moore, Eric W. and
            {VanderPlas}, Jake and Laxalde, Denis and Perktold, Josef and
            Cimrman, Robert and Henriksen, Ian and Quintero, E. A. and
            Harris, Charles R. and Archibald, Anne M. and
            Ribeiro, Ant{\^o}nio H. and Pedregosa, Fabian and
            {van Mulbregt}, Paul and {SciPy 1.0 Contributors}},
  title   = {{{SciPy} 1.0: Fundamental Algorithms for Scientific
            Computing in Python}},
  journal = {Nature Methods},
  year    = {2020},
  volume  = {17},
  pages   = {261--272},
  adsurl  = {https://rdcu.be/b08Wh},
  doi     = {10.1038/s41592-019-0686-2},
}

@ARTICLE{McCord1998,
       author = {{McCord}, T.~B. and {Hansen}, G.~B. and {Clark}, R.~N. and {Martin}, P.~D. and {Hibbitts}, C.~A. and {Fanale}, F.~P. and {Granahan}, J.~C. and {Segura}, M. and {Matson}, D.~L. and {Johnson}, T.~V. and {Carlson}, R.~W. and {Smythe}, W.~D. and {Danielson}, G.~E.},
        title = "{Non-water-ice constituents in the surface material of the icy Galilean satellites from the Galileo near-infrared mapping spectrometer investigation}",
      journal = {\jgr},
         year = 1998,
        month = apr,
       volume = {103},
       number = {E4},
        pages = {8603-8626},
          doi = {10.1029/98JE00788},
       adsurl = {https://ui.adsabs.harvard.edu/abs/1998JGR...103.8603M}
}

@INCOLLECTION{Carlson2009,
       author = {{Carlson}, R.~W. and {Calvin}, W.~M. and {Dalton}, J.~B. and {Hansen}, G.~B. and {Hudson}, R.~L. and {Johnson}, R.~E. and {McCord}, T.~B. and {Moore}, M.~H.},
        title = "{Europa's Surface Composition}",
    booktitle = {Europa},
         year = 2009,
       editor = {{Pappalardo}, Robert T. and {McKinnon}, William B. and {Khurana}, Krishan K.},
        pages = {283},
       adsurl = {https://ui.adsabs.harvard.edu/abs/2009euro.book..283C}
}

@ARTICLE{Hibbitts2007,
       author = {{Hibbitts}, C.~A. and {Szanyi}, J.},
        title = "{Physisorption of CO $_{2}$ on non-ice materials relevant to icy satellites}",
      journal = {\icarus},
         year = 2007,
        month = nov,
       volume = {191},
       number = {1},
        pages = {371-380},
          doi = {10.1016/j.icarus.2007.04.012},
       adsurl = {https://ui.adsabs.harvard.edu/abs/2007Icar..191..371H}
}

@ARTICLE{King2022Europa,
       author = {{King}, Oliver and {Fletcher}, Leigh N. and {Ligier}, Nicolas},
        title = "{Compositional Mapping of Europa Using MCMC Modeling of Near-IR VLT/SPHERE and Galileo/NIMS Observations}",
      journal = {\psj},
         year = 2022,
        month = mar,
       volume = {3},
       number = {3},
          eid = {72},
        pages = {72},
          doi = {10.3847/PSJ/ac596d},
archivePrefix = {arXiv},
       eprint = {2203.02367},
 primaryClass = {astro-ph.EP},
       adsurl = {https://ui.adsabs.harvard.edu/abs/2022PSJ.....3...72K}
}

@ARTICLE{Grundy2007,
       author = {{Grundy}, W.~M. and {Buratti}, B.~J. and {Cheng}, A.~F. and {Emery}, J.~P. and {Lunsford}, A. and {McKinnon}, W.~B. and {Moore}, J.~M. and {Newman}, S.~F. and {Olkin}, C.~B. and {Reuter}, D.~C. and {Schenk}, P.~M. and {Spencer}, J.~R. and {Stern}, S.~A. and {Throop}, H.~B. and {Weaver}, H.~A.},
        title = "{New Horizons Mapping of Europa and Ganymede}",
      journal = {Science},
         year = 2007,
        month = oct,
       volume = {318},
       number = {5848},
        pages = {234},
          doi = {10.1126/science.1147623},
       adsurl = {https://ui.adsabs.harvard.edu/abs/2007Sci...318..234G}
}

@ARTICLE{Ligier2016,
       author = {{Ligier}, N. and {Poulet}, F. and {Carter}, J. and {Brunetto}, R. and {Gourgeot}, F.},
        title = "{VLT/SINFONI Observations of Europa: New Insights into the Surface Composition}",
      journal = {\aj},
         year = 2016,
        month = jun,
       volume = {151},
       number = {6},
          eid = {163},
        pages = {163},
          doi = {10.3847/0004-6256/151/6/163},
       adsurl = {https://ui.adsabs.harvard.edu/abs/2016AJ....151..163L}
}

@ARTICLE{Trumbo2018alma,
       author = {{Trumbo}, Samantha K. and {Brown}, Michael E. and {Butler}, Bryan J.},
        title = "{ALMA Thermal Observations of Europa}",
      journal = {\aj},
         year = 2018,
        month = oct,
       volume = {156},
       number = {4},
          eid = {161},
        pages = {161},
          doi = {10.3847/1538-3881/aada87},
archivePrefix = {arXiv},
       eprint = {1808.07111},
 primaryClass = {astro-ph.EP},
       adsurl = {https://ui.adsabs.harvard.edu/abs/2018AJ....156..161T}
}

@ARTICLE{Spencer1999,
       author = {{Spencer}, John R. and {Tamppari}, Leslie K. and {Martin}, Terry Z. and {Travis}, Larry D.},
        title = "{Temperatures on Europa from Galileo Photopolarimeter-Radiometer: Nighttime Thermal Anomalies}",
      journal = {Science},
         year = 1999,
        month = may,
       volume = {284},
        pages = {1514},
          doi = {10.1126/science.284.5419.1514},
       adsurl = {https://ui.adsabs.harvard.edu/abs/1999Sci...284.1514S}
}

@article{law20233d,
  title={A 3D drizzle algorithm for JWST and practical application to the MIRI Medium Resolution Spectrometer},
  author={Law, David R and Morrison, Jane E and Argyriou, Ioannis and Patapis, Polychronis and Labiano, Alvaro and Vandenbussche, Bart},
  journal={The Astronomical Journal},
  volume={166},
  number={2},
  pages={45},
  year={2023},
  publisher={IOP Publishing}
}

@INCOLLECTION{Collins2009,
       author = {{Collins}, G. and {Nimmo}, F.},
        title = "{Chaotic Terrain on Europa}",
    booktitle = {Europa},
         year = 2009,
       editor = {{Pappalardo}, Robert T. and {McKinnon}, William B. and {Khurana}, Krishan K.},
        pages = {259},
       adsurl = {https://ui.adsabs.harvard.edu/abs/2009euro.book..259C}
}

@ARTICLE{Schmidt2011,
       author = {{Schmidt}, B.~E. and {Blankenship}, D.~D. and {Patterson}, G.~W. and {Schenk}, P.~M.},
        title = "{Active formation of `chaos terrain' over shallow subsurface water on Europa}",
      journal = {\nat},
         year = 2011,
        month = nov,
       volume = {479},
       number = {7374},
        pages = {502-505},
          doi = {10.1038/nature10608},
       adsurl = {https://ui.adsabs.harvard.edu/abs/2011Natur.479..502S}
}

@ARTICLE{Trumbo2023,
       author = {{Trumbo}, Samantha K. and {Brown}, Michael E.},
        title = "{The distribution of CO$_{2}$ on Europa indicates an internal source of carbon}",
      journal = {Science},
         year = 2023,
        month = sep,
       volume = {381},
       number = {6664},
        pages = {1308-1311},
          doi = {10.1126/science.adg4155},
archivePrefix = {arXiv},
       eprint = {2309.11684},
 primaryClass = {astro-ph.EP},
       adsurl = {https://ui.adsabs.harvard.edu/abs/2023Sci...381.1308T}
}

@ARTICLE{Sandford1990,
       author = {{Sandford}, S.~A. and {Allamandola}, L.~J.},
        title = "{The Physical and Infrared Spectral Properties of CO 2 in Astrophysical Ice Analogs}",
      journal = {\apj},
         year = 1990,
        month = may,
       volume = {355},
        pages = {357},
          doi = {10.1086/168770},
       adsurl = {https://ui.adsabs.harvard.edu/abs/1990ApJ...355..357S}
}

@ARTICLE{Galvez2008,
       author = {{G{\'a}lvez}, {\'O}scar and {Mat{\'e}}, Bel{\'e}n and {Herrero}, V{\'\i}ctor J. and {Escribano}, Rafael},
        title = "{Trapping and adsorption of CO $_{2}$ in amorphous ice: A FTIR study}",
      journal = {\icarus},
         year = 2008,
        month = oct,
       volume = {197},
       number = {2},
        pages = {599-605},
          doi = {10.1016/j.icarus.2008.05.016},
       adsurl = {https://ui.adsabs.harvard.edu/abs/2008Icar..197..599G}
}

@ARTICLE{Oancea2012,
       author = {{Oancea}, Adriana and {Grasset}, Olivier and {Le Menn}, Erwan and {Bollengier}, Olivier and {Bezacier}, Lucile and {Le Mou{\'e}lic}, St{\'e}phane and {Tobie}, Gabriel},
        title = "{Laboratory infrared reflection spectrum of carbon dioxide clathrate hydrates for astrophysical remote sensing applications}",
      journal = {\icarus},
         year = 2012,
        month = nov,
       volume = {221},
       number = {2},
        pages = {900-910},
          doi = {10.1016/j.icarus.2012.09.020},
       adsurl = {https://ui.adsabs.harvard.edu/abs/2012Icar..221..900O}
}

@ARTICLE{Schiltz2024,
       author = {{Schiltz}, L. and {Escribano}, B. and {Mu{\~n}oz Caro}, G.~M. and {Cazaux}, S. and {del Burgo Olivares}, C. and {Carrascosa}, H. and {Boszhuizen}, I. and {Gonz{\'a}lez D{\'\i}az}, C. and {Chen}, Y. -J. and {Giuliano}, B.~M. and {Caselli}, P.},
        title = "{Characterization of carbon dioxide on Ganymede and Europa supported by experiments: Effects of temperature, porosity, and mixing with water}",
      journal = {\aap},
         year = 2024,
        month = aug,
       volume = {688},
          eid = {A155},
        pages = {A155},
          doi = {10.1051/0004-6361/202449846},
archivePrefix = {arXiv},
       eprint = {2405.10605},
 primaryClass = {astro-ph.EP},
       adsurl = {https://ui.adsabs.harvard.edu/abs/2024A&A...688A.155S}
}

@ARTICLE{Gudipati2023,
       author = {{Gudipati}, Murthy S. and {Fleury}, Benjamin and {Wagner}, Robert and {Henderson}, Bryana L. and {Altwegg}, Kathrin and {Rubin}, Martin},
        title = "{Thermal behavior of astrophysical amorphous molecular ices}",
      journal = {Faraday Discussions},
         year = 2023,
        month = sep,
       volume = {245},
        pages = {467-487},
          doi = {10.1039/D3FD00048F},
archivePrefix = {arXiv},
       eprint = {2307.11275},
 primaryClass = {astro-ph.EP},
       adsurl = {https://ui.adsabs.harvard.edu/abs/2023FaDi..245..467G}
}

@ARTICLE{Villanueva2023,
       author = {{Villanueva}, G.~L. and {Hammel}, H.~B. and {Milam}, S.~N. and {Faggi}, S. and {Kofman}, V. and {Roth}, L. and {Hand}, K.~P. and {Paganini}, L. and {Stansberry}, J. and {Spencer}, J. and {Protopapa}, S. and {Strazzulla}, G. and {Cruz-Mermy}, G. and {Glein}, C.~R. and {Cartwright}, R. and {Liuzzi}, G.},
        title = "{Endogenous CO$_{2}$ ice mixture on the surface of Europa and no detection of plume activity}",
      journal = {Science},
         year = 2023,
        month = sep,
       volume = {381},
       number = {6664},
        pages = {1305-1308},
          doi = {10.1126/science.adg4270},
       adsurl = {https://ui.adsabs.harvard.edu/abs/2023Sci...381.1305V}
}

@article{Cartwright2017,
author = {Cartwright, Kenneth},
year = {2017},
month = {09},
pages = {},
title = {Simpson's Rule Cumulative Integration with MS Excel and Irregularly-spaced Data},
volume = {12},
journal = {Journal of Mathematical Science and Mathematics Education}
}

@ARTICLE{Pandya2026inpress,
       author = {{Pandya}, Ashma and {Chandra}, Swaroop and {Brown}, Michael E.},
        title = "{Formation of CO2 from Irradiated Cryogenic Carbonates}",
    journal = {Planetary Science Journal},
         year = 2026,
        pages = {in press}
}

@ARTICLE{Hibbitts2000,
       author = {{Hibbitts}, C.~A. and {McCord}, T.~B. and {Hansen}, G.~B.},
        title = "{Distributions of CO$_{2}$ and SO$_{2}$ on the surface of Callisto}",
      journal = {\jgr},
         year = 2000,
        month = sep,
       volume = {105},
       number = {E9},
        pages = {22541-22558},
          doi = {10.1029/1999JE001101},
       adsurl = {https://ui.adsabs.harvard.edu/abs/2000JGR...10522541H}
}

@INCOLLECTION{Hendrix2018book,
       author = {{Hendrix}, A.~R. and {Buratti}, B.~J. and {Cruikshank}, D.~P. and {Clark}, R.~N. and {Scipioni}, F. and {Howett}, C.~J.~A.},
        title = "{Surface Composition of Saturn's Icy Moons}",
    booktitle = {Enceladus and the Icy Moons of Saturn},
         year = 2018,
       editor = {{Schenk}, Paul M. and {Clark}, Roger N. and {Howett}, Carly J.~A. and {Verbiscer}, Anne J. and {Waite}, J. Hunter},
        pages = {307},
          doi = {10.2458/azu_uapress_9780816537075-ch015},
       adsurl = {https://ui.adsabs.harvard.edu/abs/2018eims.book..307H}
}

@ARTICLE{Verbiscer2009phoebe,
       author = {{Verbiscer}, Anne J. and {Skrutskie}, Michael F. and {Hamilton}, Douglas P.},
        title = "{Saturn's largest ring}",
      journal = {\nat},
         year = 2009,
        month = oct,
       volume = {461},
       number = {7267},
        pages = {1098-1100},
          doi = {10.1038/nature08515},
       adsurl = {https://ui.adsabs.harvard.edu/abs/2009Natur.461.1098V}
}

@ARTICLE{Nathues2017,
       author = {{Nathues}, A. and {Platz}, T. and {Thangjam}, G. and {Hoffmann}, M. and {Mengel}, K. and {Cloutis}, E.~A. and {Le Corre}, L. and {Reddy}, V. and {Kallisch}, J. and {Crown}, D.~A.},
        title = "{Evolution of Occator Crater on (1) Ceres}",
      journal = {\aj},
         year = 2017,
        month = mar,
       volume = {153},
       number = {3},
          eid = {112},
        pages = {112},
          doi = {10.3847/1538-3881/153/3/112},
       adsurl = {https://ui.adsabs.harvard.edu/abs/2017AJ....153..112N}
}

@ARTICLE{PalmerBrown2008,
       author = {{Palmer}, Eric E. and {Brown}, Robert H.},
        title = "{The stability and transport of carbon dioxide on Iapetus}",
      journal = {\icarus},
         year = 2008,
        month = may,
       volume = {195},
       number = {1},
        pages = {434-446},
          doi = {10.1016/j.icarus.2007.11.020},
       adsurl = {https://ui.adsabs.harvard.edu/abs/2008Icar..195..434P}
}

@ARTICLE{Law2026,
       author = {{Law}, David R. and {Clarke}, Melanie},
        title = "{Mitigating Resampling Artifacts for the JWST Integral-field Unit Spectrometers with Adaptive Trace Modeling}",
      journal = {\aj},
         year = 2026,
        month = may,
       volume = {171},
       number = {5},
          eid = {304},
        pages = {304},
          doi = {10.3847/1538-3881/ae589a},
archivePrefix = {arXiv},
       eprint = {2603.26916},
 primaryClass = {astro-ph.IM},
       adsurl = {https://ui.adsabs.harvard.edu/abs/2026AJ....171..304L}
}

@ARTICLE{ThelenEtAl2024,
       author = {{Thelen}, Alexander E. and {de Kleer}, Katherine and {Camarca}, Maria and {Akins}, Alex and {Gurwell}, Mark and {Butler}, Bryan and {de Pater}, Imke},
        title = "{Subsurface Thermophysical Properties of Europa's Leading and Trailing Hemispheres as Revealed by ALMA}",
      journal = {\psj},
         year = 2024,
        month = feb,
       volume = {5},
       number = {2},
          eid = {56},
        pages = {56},
          doi = {10.3847/PSJ/ad251c},
       adsurl = {https://ui.adsabs.harvard.edu/abs/2024PSJ.....5...56T}
}

@ARTICLE{ProtopapaEtAl2024,
       author = {{Protopapa}, Silvia and {Raut}, Ujjwal and {Wong}, Ian and {Stansberry}, John and {Villanueva}, Geronimo L. and {Cook}, Jason and {Holler}, Bryan and {Grundy}, William M. and {Brunetto}, Rosario and {Cartwright}, Richard J. and {Mamo}, Bereket and {Emery}, Joshua P. and {Parker}, Alex H. and {Guilbert-Lepoutre}, Aurelie and {Pinilla-Alonso}, Noemi and {Milam}, Stefanie N. and {Hammel}, Heidi B.},
        title = "{Detection of carbon dioxide and hydrogen peroxide on the stratified surface of Charon with JWST}",
      journal = {Nature Communications},
         year = 2024,
        month = dec,
       volume = {15},
       number = {1},
          eid = {8247},
        pages = {8247},
          doi = {10.1038/s41467-024-51826-4},
       adsurl = {https://ui.adsabs.harvard.edu/abs/2024NatCo..15.8247P}
}

@ARTICLE{Yoffe2026,
       author = {{Yoffe}, Gideon and {Shahaf}, Sahar},
        title = "{Spectral Decomposition Reveals Surface Processes on Europa}",
      journal = {\apj},
         year = 2026,
        month = apr,
       volume = {1001},
       number = {1},
          eid = {4},
        pages = {4},
          doi = {10.3847/1538-4357/ae50f0},
archivePrefix = {arXiv},
       eprint = {2603.10520},
 primaryClass = {astro-ph.EP},
       adsurl = {https://ui.adsabs.harvard.edu/abs/2026ApJ..1001....4Y}
}

@ARTICLE{White2012,
       author = {{White}, Douglas W. and {Mastrapa}, Rachel M.~E. and {Sandford}, Scott A.},
        title = "{Laboratory spectra of CO$_{2}$ vibrational modes in planetary ice analogs}",
      journal = {\icarus},
         year = 2012,
        month = nov,
       volume = {221},
       number = {2},
        pages = {1032-1042},
          doi = {10.1016/j.icarus.2012.10.024},
       adsurl = {https://ui.adsabs.harvard.edu/abs/2012Icar..221.1032W}
}

@ARTICLE{Fischer2017,
       author = {{Fischer}, P.~D. and {Brown}, M.~E. and {Trumbo}, S.~K. and {Hand}, K.~P.},
        title = "{Spatially resolved Spectroscopy of Europa{\textquoteright}s Large-scale Compositional Units at 3-4 {\ensuremath{\mu}}m with Keck NIRSPEC}",
      journal = {\aj},
         year = 2017,
        month = jan,
       volume = {153},
       number = {1},
          eid = {13},
        pages = {13},
          doi = {10.3847/1538-3881/153/1/13},
       adsurl = {https://ui.adsabs.harvard.edu/abs/2017AJ....153...13F}
}

@ARTICLE{Fischer2015,
       author = {{Fischer}, P.~D. and {Brown}, M.~E. and {Hand}, K.~P.},
        title = "{Spatially Resolved Spectroscopy of Europa: The Distinct Spectrum of Large-scale Chaos}",
      journal = {\aj},
         year = 2015,
        month = nov,
       volume = {150},
       number = {5},
          eid = {164},
        pages = {164},
          doi = {10.1088/0004-6256/150/5/164},
archivePrefix = {arXiv},
       eprint = {1510.07372},
 primaryClass = {astro-ph.EP},
       adsurl = {https://ui.adsabs.harvard.edu/abs/2015AJ....150..164F}
}

@ARTICLE{Trumbo2019,
       author = {{Trumbo}, Samantha K. and {Brown}, Michael E. and {Hand}, Kevin P.},
        title = "{Sodium chloride on the surface of Europa}",
      journal = {Science Advances},
         year = 2019,
        month = jun,
       volume = {5},
       number = {6},
          eid = {aaw7123},
        pages = {aaw7123},
          doi = {10.1126/sciadv.aaw7123},
       adsurl = {https://ui.adsabs.harvard.edu/abs/2019SciA....5.7123T}
}

@ARTICLE{Nordheim2018,
       author = {{Nordheim}, T.~A. and {Hand}, K.~P. and {Paranicas}, C.},
        title = "{Preservation of potential biosignatures in the shallow subsurface of Europa}",
      journal = {Nature Astronomy},
         year = 2018,
        month = jul,
       volume = {2},
        pages = {673-679},
          doi = {10.1038/s41550-018-0499-8},
       adsurl = {https://ui.adsabs.harvard.edu/abs/2018NatAs...2..673N}
}

@ARTICLE{Paranicas2001,
       author = {{Paranicas}, C. and {Carlson}, R.~W. and {Johnson}, R.~E.},
        title = "{Electron bombardment of Europa}",
      journal = {\grl},
         year = 2001,
        month = feb,
       volume = {28},
       number = {4},
        pages = {673-676},
          doi = {10.1029/2000GL012320},
       adsurl = {https://ui.adsabs.harvard.edu/abs/2001GeoRL..28..673P}
}

@ARTICLE{cartwright2024,
       author = {{Cartwright}, Richard J. and {Villanueva}, Geronimo L. and {Holler}, Bryan J. and {Camarca}, Maria and {Faggi}, Sara and {Neveu}, Marc and {Roth}, Lorenz and {Raut}, Ujjwal and {Glein}, Christopher R. and {Castillo-Rogez}, Julie C. and {Malaska}, Michael J. and {Bockel{\'e}e-Morvan}, Dominique and {Nordheim}, Tom A. and {Hand}, Kevin P. and {Strazzulla}, Giovanni and {Pendleton}, Yvonne J. and {de Kleer}, Katherine and {Beddingfield}, Chloe B. and {de Pater}, Imke and {Cruikshank}, Dale P. and {Protopapa}, Silvia},
        title = "{Revealing Callisto's Carbon-rich Surface and CO$_{2}$ Atmosphere with JWST}",
      journal = {\psj},
         year = 2024,
        month = mar,
       volume = {5},
       number = {3},
          eid = {60},
        pages = {60},
          doi = {10.3847/PSJ/ad23e6},
archivePrefix = {arXiv},
       eprint = {2401.17236},
 primaryClass = {astro-ph.EP},
       adsurl = {https://ui.adsabs.harvard.edu/abs/2024PSJ.....5...60C}
}

@ARTICLE{Zahnle1998,
       author = {{Zahnle}, Kevin and {Dones}, Luke and {Levison}, Harold F.},
        title = "{Cratering Rates on the Galilean Satellites}",
      journal = {\icarus},
         year = 1998,
        month = dec,
       volume = {136},
       number = {2},
        pages = {202-222},
          doi = {10.1006/icar.1998.6015},
       adsurl = {https://ui.adsabs.harvard.edu/abs/1998Icar..136..202Z}
}

@ARTICLE{Brown2025,
       author = {{Brown}, Michael E. and {Trumbo}, Samantha K. and {Belyakov}, Matthew and {Davis}, M. Ryleigh and {Pandya}, Ashma},
        title = "{A JWST Study of CO$_{2}$ on the Satellites of Saturn}",
      journal = {\psj},
         year = 2025,
        month = jul,
       volume = {6},
       number = {7},
          eid = {180},
        pages = {180},
          doi = {10.3847/PSJ/ade807},
archivePrefix = {arXiv},
       eprint = {2506.19921},
 primaryClass = {astro-ph.EP},
       adsurl = {https://ui.adsabs.harvard.edu/abs/2025PSJ.....6..180B}
}

@ARTICLE{Hansen2008,
       author = {{Hansen}, Gary B. and {McCord}, Thomas B.},
        title = "{Widespread CO$_{2}$ and other non-ice compounds on the anti-Jovian and trailing sides of Europa from Galileo/NIMS observations}",
      journal = {\grl},
         year = 2008,
        month = jan,
       volume = {35},
       number = {1},
          eid = {L01202},
        pages = {L01202},
          doi = {10.1029/2007GL031748},
       adsurl = {https://ui.adsabs.harvard.edu/abs/2008GeoRL..35.1202H}
}

@ARTICLE{Colina1997,
       author = {{Colina}, Luis and {Bohlin}, Ralph},
        title = "{Absolute Flux Distributions of Solar Analogs from the UV to the Near-IR}",
      journal = {\aj},
         year = 1997,
        month = mar,
       volume = {113},
        pages = {1138-1144},
          doi = {10.1086/118332},
       adsurl = {https://ui.adsabs.harvard.edu/abs/1997AJ....113.1138C}
}

@ARTICLE{Bockelee-Morvan2024,
       author = {{Bockel{\'e}e-Morvan}, D. and {Lellouch}, E. and {Poch}, O. and {Quirico}, E. and {Cazaux}, S. and {de Pater}, I. and {Fouchet}, T. and {Fry}, P.~M. and {Rodriguez-Ovalle}, P. and {Tosi}, F. and {Wong}, M.~H. and {Boshuizen}, I. and {de Kleer}, K. and {Fletcher}, L.~N. and {Meunier}, L. and {Mura}, A. and {Roth}, L. and {Saur}, J. and {Schmitt}, B. and {Trumbo}, S.~K. and {Brown}, M.~E. and {O'Donoghue}, J. and {Orton}, G.~S. and {Showalter}, M.~R.},
        title = "{Composition and thermal properties of Ganymede's surface from JWST/NIRSpec and MIRI observations}",
      journal = {\aap},
         year = 2024,
        month = jan,
       volume = {681},
          eid = {A27},
        pages = {A27},
          doi = {10.1051/0004-6361/202347326},
archivePrefix = {arXiv},
       eprint = {2310.13982},
 primaryClass = {astro-ph.EP},
       adsurl = {https://ui.adsabs.harvard.edu/abs/2024A&A...681A..27B}
}

@ARTICLE{Bernstein2005,
       author = {{Bernstein}, Max P. and {Cruikshank}, Dale P. and {Sandford}, Scott A.},
        title = "{Near-infrared laboratory spectra of solid H $_{2}$O/CO $_{2}$ and CH $_{3}$OH/CO $_{2}$ ice mixtures}",
      journal = {\icarus},
         year = 2005,
        month = dec,
       volume = {179},
       number = {2},
        pages = {527-534},
          doi = {10.1016/j.icarus.2005.07.009},
       adsurl = {https://ui.adsabs.harvard.edu/abs/2005Icar..179..527B}
}

@ARTICLE{Fray2009,
       author = {{Fray}, N. and {Schmitt}, B.},
        title = "{Sublimation of ices of astrophysical interest: A bibliographic review}",
      journal = {\planss},
         year = 2009,
        month = dec,
       volume = {57},
       number = {14-15},
        pages = {2053-2080},
          doi = {10.1016/j.pss.2009.09.011},
       adsurl = {https://ui.adsabs.harvard.edu/abs/2009P&SS...57.2053F}
}

@ARTICLE{Ehrenfreund1997,
       author = {{Ehrenfreund}, P. and {Boogert}, A.~C.~A. and {Gerakines}, P.~A. and {Tielens}, A.~G.~G.~M. and {van Dishoeck}, E.~F.},
        title = "{Infrared spectroscopy of interstellar apolar ice analogs}",
      journal = {\aap},
         year = 1997,
        month = dec,
       volume = {328},
        pages = {649-669},
       adsurl = {https://ui.adsabs.harvard.edu/abs/1997A&A...328..649E}
}

@ARTICLE{Cartwright2025,
       author = {{Cartwright}, Richard J. and {Hibbitts}, Charles A. and {Holler}, Bryan J. and {Raut}, Ujjwal and {Nordheim}, Tom A. and {Neveu}, Marc and {Protopapa}, Silvia and {Glein}, Christopher R. and {Leonard}, Erin J. and {Roth}, Lorenz and {Beddingfield}, Chloe B. and {Villanueva}, Geronimo L.},
        title = "{JWST Reveals Spectral Tracers of Recent Surface Modification on Europa}",
      journal = {\psj},
         year = 2025,
        month = may,
       volume = {6},
       number = {5},
          eid = {125},
        pages = {125},
          doi = {10.3847/PSJ/adcab9},
archivePrefix = {arXiv},
       eprint = {2504.05283},
 primaryClass = {astro-ph.EP},
       adsurl = {https://ui.adsabs.harvard.edu/abs/2025PSJ.....6..125C}
}

@article{Leonard2024,
    author = {{Leonard},Erin J. and {Patthoff}, Alex D. and {Senske}, David A.},
    title = "{Global Geologic Map of Europa}",
    journal = {US Geological Survey},
    year = 2024,
    doi={10.3133/sim3513},
}

@ARTICLE{Brown2013,
       author = {{Brown}, M.~E. and {Hand}, K.~P.},
        title = "{Salts and Radiation Products on the Surface of Europa}",
      journal = {\aj},
         year = 2013,
        month = apr,
       volume = {145},
       number = {4},
          eid = {110},
        pages = {110},
          doi = {10.1088/0004-6256/145/4/110},
archivePrefix = {arXiv},
       eprint = {1303.0894},
 primaryClass = {astro-ph.EP},
       adsurl = {https://ui.adsabs.harvard.edu/abs/2013AJ....145..110B}
}

@ARTICLE{Hibbitts2003,
       author = {{Hibbitts}, C.~A. and {Pappalardo}, R.~T. and {Hansen}, G.~B. and {McCord}, T.~B.},
        title = "{Carbon dioxide on Ganymede}",
      journal = {Journal of Geophysical Research (Planets)},
         year = 2003,
        month = may,
       volume = {108},
       number = {E5},
          eid = {5036},
        pages = {5036},
          doi = {10.1029/2002JE001956},
       adsurl = {https://ui.adsabs.harvard.edu/abs/2003JGRE..108.5036H}
}

@ARTICLE{Hibbitts2002,
       author = {{Hibbitts}, C.~A. and {Klemaszewski}, J.~E. and {McCord}, T.~B. and {Hansen}, G.~B. and {Greeley}, R.},
        title = "{CO$_{2}$-rich impact craters on Callisto}",
      journal = {Journal of Geophysical Research (Planets)},
         year = 2002,
        month = oct,
       volume = {107},
       number = {E10},
          eid = {5084},
        pages = {5084},
          doi = {10.1029/2000JE001412},
       adsurl = {https://ui.adsabs.harvard.edu/abs/2002JGRE..107.5084H}
}

@ARTICLE{Gomis2005,
       author = {{Gomis}, O. and {Strazzulla}, G.},
        title = "{CO $_{2}$ production by ion irradiation of H $_{2}$O ice on top of carbonaceous materials and its relevance to the Galilean satellites}",
      journal = {\icarus},
         year = 2005,
        month = oct,
       volume = {177},
       number = {2},
        pages = {570-576},
          doi = {10.1016/j.icarus.2005.04.003},
       adsurl = {https://ui.adsabs.harvard.edu/abs/2005Icar..177..570G}
}

@ARTICLE{Hand2012,
       author = {{Hand}, K.~P. and {Carlson}, R.~W.},
        title = "{Laboratory spectroscopic analyses of electron irradiated alkanes and alkenes in solar system ices}",
      journal = {Journal of Geophysical Research (Planets)},
         year = 2012,
        month = mar,
       volume = {117},
       number = {E3},
          eid = {E03008},
        pages = {E03008},
          doi = {10.1029/2011JE003888},
       adsurl = {https://ui.adsabs.harvard.edu/abs/2012JGRE..117.3008H}
}

@ARTICLE{Gordon2022,
       author = {{Gordon}, Karl D. and {Bohlin}, Ralph and {Sloan}, G.~C. and {Rieke}, George and {Volk}, Kevin and {Boyer}, Martha and {Muzerolle}, James and {Schlawin}, Everett and {Deustua}, Susana E. and {Hines}, Dean C. and {Kraemer}, Kathleen E. and {Mullally}, Susan E. and {Su}, Kate Y.~L.},
        title = "{The James Webb Space Telescope Absolute Flux Calibration. I. Program Design and Calibrator Stars}",
      journal = {\aj},
         year = 2022,
        month = jun,
       volume = {163},
       number = {6},
          eid = {267},
        pages = {267},
          doi = {10.3847/1538-3881/ac66dc},
archivePrefix = {arXiv},
       eprint = {2204.06500},
 primaryClass = {astro-ph.IM},
       adsurl = {https://ui.adsabs.harvard.edu/abs/2022AJ....163..267G}
}

@ARTICLE{Bottke2013,
       author = {{Bottke}, William F. and {Vokrouhlick{\'y}}, David and {Nesvorn{\'y}}, David and {Moore}, Jeffrey M.},
        title = "{Black rain: The burial of the Galilean satellites in irregular satellite debris}",
      journal = {\icarus},
         year = 2013,
        month = apr,
       volume = {223},
       number = {2},
        pages = {775-795},
          doi = {10.1016/j.icarus.2013.01.008},
       adsurl = {https://ui.adsabs.harvard.edu/abs/2013Icar..223..775B}
}

@ARTICLE{Hand2007,
       author = {{Hand}, Kevin P. and {Carlson}, Robert W. and {Chyba}, Christopher F.},
        title = "{Energy, Chemical Disequilibrium, and Geological Constraints on Europa}",
      journal = {Astrobiology},
         year = 2007,
        month = dec,
       volume = {7},
       number = {6},
        pages = {1006-1022},
          doi = {10.1089/ast.2007.0156},
       adsurl = {https://ui.adsabs.harvard.edu/abs/2007AsBio...7.1006H}
}

@ARTICLE{Hand2013,
       author = {{Hand}, K.~P. and {Brown}, M.~E.},
        title = "{Keck II Observations of Hemispherical Differences in H$_{2}$O$_{2}$ on Europa}",
      journal = {\apjl},
         year = 2013,
        month = apr,
       volume = {766},
       number = {2},
          eid = {L21},
        pages = {L21},
          doi = {10.1088/2041-8205/766/2/L21},
archivePrefix = {arXiv},
       eprint = {1303.5895},
 primaryClass = {astro-ph.EP},
       adsurl = {https://ui.adsabs.harvard.edu/abs/2013ApJ...766L..21H}
}

@ARTICLE{Gerakines1995,
       author = {{Gerakines}, P.~A. and {Schutte}, W.~A. and {Greenberg}, J.~M. and {van Dishoeck}, E.~F.},
        title = "{The infrared band strengths of H\_2\_O, CO and CO\_2\_ in laboratory simulations of astrophysical ice mixtures.}",
      journal = {\aap},
         year = 1995,
        month = apr,
       volume = {296},
        pages = {810},
          doi = {10.48550/arXiv.astro-ph/9409076},
archivePrefix = {arXiv},
       eprint = {astro-ph/9409076},
 primaryClass = {astro-ph},
       adsurl = {https://ui.adsabs.harvard.edu/abs/1995A&A...296..810G}
}

@ARTICLE{Loeffler2005,
       author = {{Loeffler}, M.~J. and {Baratta}, G.~A. and {Palumbo}, M.~E. and {Strazzulla}, G. and {Baragiola}, R.~A.},
        title = "{CO$_{2}$ synthesis in solid CO by Lyman-{\ensuremath{\alpha}} photons and 200 keV protons}",
      journal = {\aap},
         year = 2005,
        month = may,
       volume = {435},
       number = {2},
        pages = {587-594},
          doi = {10.1051/0004-6361:20042256},
       adsurl = {https://ui.adsabs.harvard.edu/abs/2005A&A...435..587L}
}

@ARTICLE{Tribbett2022,
       author = {{Tribbett}, Patrick D. and {Loeffler}, Mark J.},
        title = "{Thermal Reactions between H$_{2}$S and O$_{3}$: Implications for Europa Surface Chemistry}",
      journal = {\psj},
         year = 2022,
        month = oct,
       volume = {3},
       number = {10},
          eid = {233},
        pages = {233},
          doi = {10.3847/PSJ/ac9236},
       adsurl = {https://ui.adsabs.harvard.edu/abs/2022PSJ.....3..233T}
}

@ARTICLE{Chandra2026,
       author = {{Chandra}, Swaroop and {Denman}, William T.~P. and {Brown}, Michael E.},
        title = "{The Fate of Frozen Carbonated Water at Europa-like Conditions}",
      journal = {arXiv e-prints},
         year = 2026,
        month = apr,
          eid = {arXiv:2604.08811},
        pages = {arXiv:2604.08811},
archivePrefix = {arXiv},
       eprint = {2604.08811},
 primaryClass = {astro-ph.EP},
       adsurl = {https://ui.adsabs.harvard.edu/abs/2026arXiv260408811C}
}

@ARTICLE{Hudson2025,
       author = {{Hudson}, Reggie L. and {Yarnall}, Yukiko Y. and {Materese}, Christopher K.},
        title = "{Carbon Dioxide Ices{\textemdash}A Sexagennial Update of Infrared Intensities, Band Shapes, and the Formation and Destruction of Crystalline CO$_{2}$}",
      journal = {\apj},
         year = 2025,
        month = dec,
       volume = {995},
       number = {1},
          eid = {89},
        pages = {89},
          doi = {10.3847/1538-4357/ae1125},
       adsurl = {https://ui.adsabs.harvard.edu/abs/2025ApJ...995...89H}
}

@ARTICLE{Falk1987,
       author = {{Falk}, M.},
        title = "{Amorphous solid carbon dioxide}",
      journal = {\jcp},
         year = 1987,
        month = jan,
       volume = {86},
        pages = {560-564},
          doi = {10.1063/1.452307},
       adsurl = {https://ui.adsabs.harvard.edu/abs/1987JChPh..86..560F}
}

@ARTICLE{Loeffler2013,
       author = {{Loeffler}, Mark J. and {Hudson}, Reggie L.},
        title = "{Low-temperature thermal reactions between SO$_{2}$ and H$_{2}$O$_{2}$ and their relevance to the jovian icy satellites}",
      journal = {\icarus},
         year = 2013,
        month = may,
       volume = {224},
       number = {1},
        pages = {257-259},
          doi = {10.1016/j.icarus.2013.02.005},
       adsurl = {https://ui.adsabs.harvard.edu/abs/2013Icar..224..257L}
}

@ARTICLE{Loeffler2015,
       author = {{Loeffler}, Mark J. and {Hudson}, Reggie L.},
        title = "{Descent without Modification? The Thermal Chemistry of H2O2on Europa and Other Icy Worlds}",
      journal = {Astrobiology},
         year = 2015,
        month = jun,
       volume = {15},
       number = {6},
        pages = {453-461},
          doi = {10.1089/ast.2014.1195},
       adsurl = {https://ui.adsabs.harvard.edu/abs/2015AsBio..15..453L}
}

@ARTICLE{Loeffler2016,
       author = {{Loeffler}, Mark J. and {Hudson}, Reggie L.},
        title = "{What Is Eating Ozone? Thermal Reactions between SO$_{2}$ and O$_{3}$: Implications for Icy Environments}",
      journal = {\apjl},
         year = 2016,
        month = dec,
       volume = {833},
       number = {1},
          eid = {L9},
        pages = {L9},
          doi = {10.3847/2041-8213/833/1/L9},
       adsurl = {https://ui.adsabs.harvard.edu/abs/2016ApJ...833L...9L}
}

@INPROCEEDINGS{Daubar2023,
       author = {{Daubar}, Ingrid and {Hayes}, Alexander G. and {Collins}, Geoffrey and {Craft}, Kathleen L. and {Rathbun}, Julie and {Spencer}, John R. and {Wyrick}, Danielle Y. and {Bland}, Michael T. and {Davies}, Ashley Gerard and {Ernst}, Carolyn M. and {Howell}, Samuel M. and {Leonard}, Erin Janelle and {McEwen}, Alfred S. and {Moore}, Jeffery and {Phillips}, Cynthia B. and {Prockter}, Louise M. and {Quick}, Lynnae C. and {Scully}, Jennifer E.~C. and {Soderblom}, Jason M. and {Brooks}, Shawn M. and {Cable}, Morgan L. and {Cameron}, Marissa Elizabeth and {Chan}, Kristian and {Chivers}, Chase and {Choukroun}, Mathieu and {Cochrane}, Corey and {Diniega}, Serina and {Dombard}, Andrew J. and {Elder}, Catherine M. and {Gerekos}, Christopher and {Glein}, Christopher R. and {Greathouse}, Thomas K. and {Grima}, Cyril and {Gudipati}, Murthy S. and {Hand}, Kevin P. and {Hansen}, Candice J. and {Hayne}, Paul Ottinger and {Hedman}, Matthew M. and {Hughson}, Kynan and {Jia}, Xianzhe and {Lawrence}, Justin and {Meyer}, Heather M. and {Miller}, Kelly E. and {Parekh}, Rutu and {Patterson}, Gerald and {Persaud}, Divya M. and {Piqueux}, Sylvain and {Retherford}, Kurt D. and {Scanlan}, Kirk Michael and {Schenk}, Paul and {Schmidt}, Britney and {Schroeder}, Dustin M. and {Steinbr{\"u}gge}, Gregor and {Stern}, S. Alan and {Tobie}, Gabriel and {Withers}, Paul and {Young}, Duncan A. and {Buratti}, Bonnie J. and {Korth}, Haje and {Senske}, David and {Pappalardo}, Robert T.},
        title = "{Planned Geological Investigations of the Europa Clipper Mission}",
    booktitle = {AGU Fall Meeting Abstracts},
         year = 2023,
       series = {AGU Fall Meeting Abstracts},
       volume = {2023},
        month = dec,
          eid = {P43B-03},
        pages = {P43B-03},
       adsurl = {https://ui.adsabs.harvard.edu/abs/2023AGUFM.P43B..03D}
}

@ARTICLE{Bishop2021,
       author = {{Bishop}, J.~L. and {King}, S.~J. and {Lane}, M.~D. and {Brown}, A.~J. and {Lafuente}, B. and {Hiroi}, T. and {Roberts}, R. and {Swayze}, G.~A. and {Lin}, J.-F. and {S{\'a}nchez Rom{\'a}n}, M.},
        title = "{Spectral Properties of Anhydrous Carbonates and Nitrates}",
      journal = {Earth and Space Science},
         year = 2021,
        month = oct,
       volume = {8},
       number = {10},
          eid = {e01844},
        pages = {e01844},
          doi = {10.1029/2021EA001844},
       adsurl = {https://ui.adsabs.harvard.edu/abs/2021E&SS....801844B}
}

@ARTICLE{He2018,
       author = {{He}, Jiao and {Emtiaz}, SM and {Boogert}, Adwin and {Vidali}, Gianfranco},
        title = "{The $^{12}$CO$_{2}$ and $^{13}$CO$_{2}$ Absorption Bands as Tracers of the Thermal History of Interstellar Icy Grain Mantles}",
      journal = {\apj},
         year = 2018,
        month = dec,
       volume = {869},
       number = {1},
          eid = {41},
        pages = {41},
          doi = {10.3847/1538-4357/aae9dc},
archivePrefix = {arXiv},
       eprint = {1810.07754},
 primaryClass = {astro-ph.IM},
       adsurl = {https://ui.adsabs.harvard.edu/abs/2018ApJ...869...41H}
}

@ARTICLE{Kadoya2025,
       author = {{Kadoya}, Shintaro and {Sekine}, Yasuhito and {Kodama}, Takanori},
        title = "{Equatorial CO$_{2}$ Distribution Suggests Active CO$_{2}$ Supply on Europa}",
      journal = {\psj},
         year = 2025,
        month = apr,
       volume = {6},
       number = {4},
          eid = {102},
        pages = {102},
          doi = {10.3847/PSJ/adc37f},
       adsurl = {https://ui.adsabs.harvard.edu/abs/2025PSJ.....6..102K}
}

@ARTICLE{Costello2021,
       author = {{Costello}, E.~S. and {Phillips}, C.~B. and {Lucey}, P.~G. and {Ghent}, R.~R.},
        title = "{Impact gardening on Europa and repercussions for possible biosignatures}",
      journal = {Nature Astronomy},
         year = 2021,
        month = jul,
       volume = {5},
        pages = {951-956},
          doi = {10.1038/s41550-021-01393-1},
       adsurl = {https://ui.adsabs.harvard.edu/abs/2021NatAs...5..951C}
}

@ARTICLE{Cooper2001,
       author = {{Cooper}, John F. and {Johnson}, Robert E. and {Mauk}, Barry H. and {Garrett}, Henry B. and {Gehrels}, Neil},
        title = "{Energetic Ion and Electron Irradiation of the Icy Galilean Satellites}",
      journal = {\icarus},
         year = 2001,
        month = jan,
       volume = {149},
       number = {1},
        pages = {133-159},
          doi = {10.1006/icar.2000.6498},
       adsurl = {https://ui.adsabs.harvard.edu/abs/2001Icar..149..133C}
}

@ARTICLE{Greenberg1999,
       author = {{Greenberg}, Richard and {Hoppa}, Gregory V. and {Tufts}, B.~R. and {Geissler}, Paul and {Riley}, Jeannemarie and {Kadel}, Steven},
        title = "{Chaos on Europa}",
      journal = {\icarus},
         year = 1999,
        month = oct,
       volume = {141},
       number = {2},
        pages = {263-286},
          doi = {10.1006/icar.1999.6187},
       adsurl = {https://ui.adsabs.harvard.edu/abs/1999Icar..141..263G}
}

@ARTICLE{Collins2000,
       author = {{Collins}, G.~C. and {Head}, J.~W. and {Pappalardo}, R.~T. and {Spaun}, N.~A.},
        title = "{Evaluation of models for the formation of chaotic terrain on Europa}",
      journal = {\jgr},
         year = 2000,
        month = jan,
       volume = {105},
       number = {E1},
        pages = {1709-1716},
          doi = {10.1029/1999JE001143},
       adsurl = {https://ui.adsabs.harvard.edu/abs/2000JGR...105.1709C}
}

@ARTICLE{Pappalardo2004,
       author = {{Pappalardo}, Robert T. and {Barr}, Amy C.},
        title = "{The origin of domes on Europa: The role of thermally induced compositional diapirism}",
      journal = {\grl},
         year = 2004,
        month = jan,
       volume = {31},
       number = {1},
          eid = {L01701},
        pages = {L01701},
          doi = {10.1029/2003GL019202},
       adsurl = {https://ui.adsabs.harvard.edu/abs/2004GeoRL..31.1701P}
}

@ARTICLE{Michaut2014,
       author = {{Michaut}, Chlo{\'e} and {Manga}, Michael},
        title = "{Domes, pits, and small chaos on Europa produced by water sills}",
      journal = {Journal of Geophysical Research (Planets)},
         year = 2014,
        month = mar,
       volume = {119},
       number = {3},
        pages = {550-573},
          doi = {10.1002/2013JE004558},
       adsurl = {https://ui.adsabs.harvard.edu/abs/2014JGRE..119..550M}
}

@ARTICLE{Chivers2023,
       author = {{Chivers}, C.~J. and {Buffo}, J.~J. and {Schmidt}, B.~E.},
        title = "{Stable Brine Layers beneath Europa's Chaos}",
      journal = {\psj},
         year = 2023,
        month = sep,
       volume = {4},
       number = {9},
          eid = {159},
        pages = {159},
          doi = {10.3847/PSJ/acea75},
       adsurl = {https://ui.adsabs.harvard.edu/abs/2023PSJ.....4..159C}
}
\bibliographystyle{aasjournalv7}

\end{document}